\documentclass[aps, pra, 10pt, twocolumn, superscriptaddress, floatfix, longbibliography]{revtex4-1}
\usepackage{anyfontsize}
\usepackage{graphicx}
\usepackage{tikz}
\usetikzlibrary{arrows.meta}
\usetikzlibrary{calc}
\usetikzlibrary{decorations.markings}
\tikzset{
  mid arrow/.style={
    postaction={
      decorate,
      decoration={
        markings,
        mark=at position 0.5 with {\arrow[xshift=0.9mm]{Stealth[length=1.5mm,inset=0.2mm]}}
      }
    }
  }
}
\usepackage{placeins} 
\usepackage{amssymb}
\usepackage{amsmath}
\usepackage{mathtools}
\usepackage{skak}
\usepackage{verbatim}
\usepackage{enumitem}
\usepackage{nicefrac}
\usepackage{bm}
\usepackage[unicode=true, bookmarks=false, breaklinks=false,pdfborder={0 0 1},backref=false,colorlinks=true]{hyperref}
\hypersetup{
 linkcolor=[rgb]{0,0,1},citecolor=[rgb]{0,0,1},urlcolor=[rgb]{0,0,1}}
\mathchardef\myphen="2D
\begin{document}
\title{Pairing in models of high-$\bm{T_\mathrm{c}}$ superconductivity governed by an emergent resonance}
\author{Tizian~Blatz}
\email{blatz.tizian@physik.uni-muenchen.de}
\affiliation{Department of Physics and Arnold Sommerfeld Center for Theoretical Physics (ASC), Ludwig-Maximilians-Universit\"at M\"unchen, Theresienstr. 37, M\"unchen D-80333, Germany}
\affiliation{Munich Center for Quantum Science and Technology (MCQST), Schellingstr. 4, M\"unchen D-80799, Germany}
\author{Pit~Bermes}
\affiliation{Department of Physics and Arnold Sommerfeld Center for Theoretical Physics (ASC), Ludwig-Maximilians-Universit\"at M\"unchen, Theresienstr. 37, M\"unchen D-80333, Germany}
\affiliation{Munich Center for Quantum Science and Technology (MCQST), Schellingstr. 4, M\"unchen D-80799, Germany}
\author{Hannah~Lange}
\affiliation{Department of Physics and Arnold Sommerfeld Center for Theoretical Physics (ASC), Ludwig-Maximilians-Universit\"at M\"unchen, Theresienstr. 37, M\"unchen D-80333, Germany}
\affiliation{Munich Center for Quantum Science and Technology (MCQST), Schellingstr. 4, M\"unchen D-80799, Germany}
\author{Ulrich~Schollwöck}
\affiliation{Department of Physics and Arnold Sommerfeld Center for Theoretical Physics (ASC), Ludwig-Maximilians-Universit\"at M\"unchen, Theresienstr. 37, M\"unchen D-80333, Germany}
\affiliation{Munich Center for Quantum Science and Technology (MCQST), Schellingstr. 4, M\"unchen D-80799, Germany}
\author{Fabian~Grusdt}
\email{fabian.grusdt@lmu.de}
\affiliation{Department of Physics and Arnold Sommerfeld Center for Theoretical Physics (ASC), Ludwig-Maximilians-Universit\"at M\"unchen, Theresienstr. 37, M\"unchen D-80333, Germany}
\affiliation{Munich Center for Quantum Science and Technology (MCQST), Schellingstr. 4, M\"unchen D-80799, Germany}
\author{Annabelle~Bohrdt}
\email{a.bohrdt@lmu.de}
\affiliation{Department of Physics and Arnold Sommerfeld Center for Theoretical Physics (ASC), Ludwig-Maximilians-Universit\"at M\"unchen, Theresienstr. 37, M\"unchen D-80333, Germany}
\affiliation{Munich Center for Quantum Science and Technology (MCQST), Schellingstr. 4, M\"unchen D-80799, Germany}
\date{\today}
\begin{abstract}
    Despite decades of numerical and experimental progress, the microscopic organizing principle underlying the rich pairing physics in Hubbard and $t$-$J$ models of high-$T_\mathrm{c}$ superconductivity has remained elusive. 
    Combining large-scale numerical simulations with analytical theory, we discover a crossover between extended and tightly bound pairs, common to both models.
    This crossover is governed by an emergent resonance between two qualitatively distinct microscopic pairing channels: magnetic-polaron pairs and tightly bound dopant pairs.
    A two-channel theory provides a quantitative framework for understanding the pair wavefunction and binding energy.
    Remarkably, Hubbard and $t$-$J$ models at cuprate-relevant parameters lie close to this resonance. 
    Our results thus identify the emergent resonance as an organizing principle governing their low-energy pairing physics.
\end{abstract}
\maketitle
%
%
Since the discovery of high-$T_\mathrm{c}$ superconductors forty years ago~\cite{Bednorz1986-PossibleHighTcSuperconductivity}, the microscopic origins of unconventional superconductivity have been debated.
While antiferromagnetic (AFM) spin fluctuations are known to play a key role~\cite{Scalapino1986,Vilardi2019}, the short coherence length of Cooper pairs in underdoped cuprates, extending over only a few lattice spacings~\cite{Emery1997-SpingapProximityEffect, Emery1999-LocalElectronicStructure}, suggests proximity to a strong-coupling pairing regime.
This idea has motivated scenarios of a crossover between Bose-Einstein condensation (BEC) of tightly bound pairs and conventional Bardeen-Cooper-Schrieffer (BCS) superconductivity~\cite{Randeria1989-BoundStatesCooper, Chen2005-BCSBECCrossover, Chen2024-WhenSuperconductivityCrosses}, yet the underlying microscopic mechanism remains unclear. Although the existence of a genuine BEC regime remains debated~\cite{Chen1999-SuperconductingTransitionsPseudogap,Sous2023-AbsenceBCSBECCrossover,Chen2024-TestBCSBECCrossover}, recent experiments reporting signatures consistent with crossover physics in cuprates~\cite{Jeong2026-BCSBECCrossoverDriven} have renewed interest in BCS-BEC scenarios.

Theoretical modeling of high-$T_\mathrm{c}$ superconductors is exceptionally challenging.
Commonly used Hubbard and $t$-$J$ models~\cite{Anderson1987-ResonatingValenceBond, Zhang1988-EffectiveHamiltonianSuperconducting} are well within the strong-coupling regime, severely limiting analytical approaches. 
Numerical approaches, meanwhile, face exponential scaling with system size or the fermion sign problem and the challenge to resolve competing ordered phases sensitive to small parameter variations~\cite{Corboz2014-CompetingStates$t$$J$,Qin2020-AbsenceSuperconductivityPure,Roth2025-SuperconductivityTwodimensionalHubbard,Xu2024-CoexistenceSuperconductivityPartially}.
Overcoming these challenges calls for combining complementary approaches.
This strategy has already enabled impressive progress by integrating different numerical methods~\cite{LeBlanc2015,Xu2024-CoexistenceSuperconductivityPartially}, but can also be adapted to realize `handshakes' between microscopic analytical theories and large-scale numerical simulations.
Such an interplay is common in atomic~\cite{Giorgini2008} and nuclear physics~\cite{Hammer2020}, and represents a new opportunity for understanding strongly correlated fermions.

Here we combine large-scale numerical simulations with microscopic analytical theory to identify an organizing principle governing pairing in Hubbard and $t$-$J$ models supplemented by diagonal hopping ($t'$) and nearest-neighbor interactions ($V$).
Density-matrix renormalization group (DMRG) and complementary neural quantum state (NQS) simulations on lattices of up to $10\times10$ sites reveal a crossover between two distinct pairing regimes.
An analytical two-channel theory~\cite{Homeier2025-FeshbachHypothesisHighTc,Bermes2026-TwochannelPhysicsLightly} explains this crossover in terms of an emergent resonance.
Notably, we find the phenomenology to be common to Hubbard and $t$-$J$ models.

\begin{figure*}[t!!]
\centering
\includegraphics[width=\textwidth]{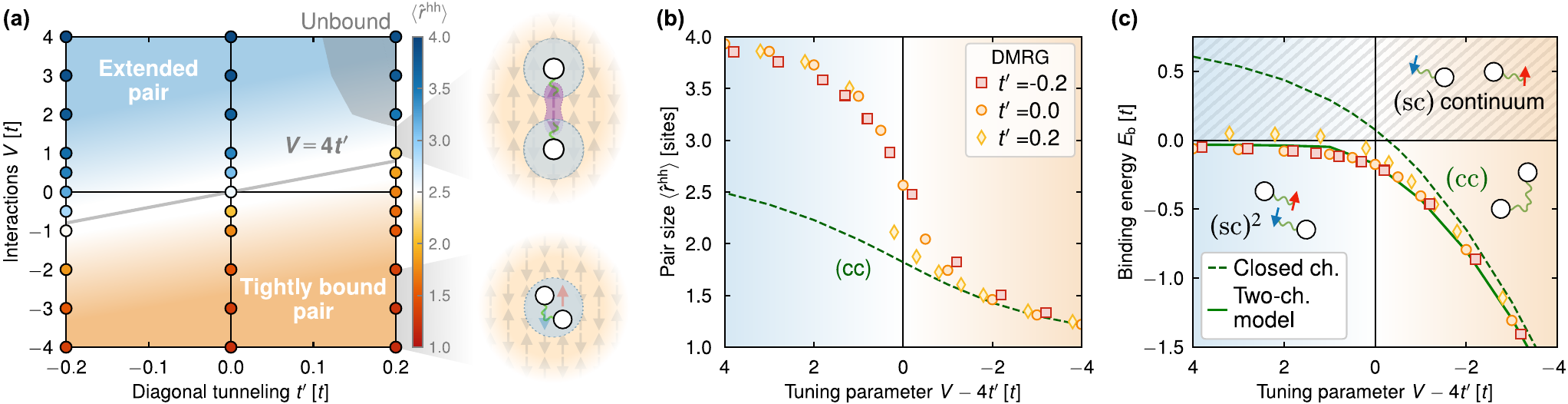}
\caption{\textbf{Crossover from extended to tightly bound pairs, tuned by $\bm{t'}$ and $\bm{V}$.}  
    The pair size and binding energy provide complementary signatures of a qualitative reorganization of the pairing structure, governed by the combined parameter $V-4t'$.
    (\textbf{a}) Two-dopant pairing diagram derived from the pair size $\langle \hat{r}^\mathrm{hh} \rangle = \nicefrac{1}{2} \sum_{\mathbf{i}_0, \mathbf{j} \neq \mathbf{i}_0} |\mathbf{i}_0 - \mathbf{j}| \langle \hat{n}^{\rm h}_{\mathbf{i}_0} \hat{n}^{\rm h}_{\mathbf{j}} \rangle$.
    The crossover near $V = 4 t'$ (gray line) separates large- and small-pair regimes, indicated by the colored background (guide to the eye) and illustrated on the right. 
    (\textbf{b}) Plotted against $V-4 t'$, the data from (a) approximately collapse onto a single curve, revealing a rapid change in pair size near $V=4t'$ and agreement with theoretical predictions for the $\mathrm{(cc)}$ pair size when $V< 4 t'$.
    (\textbf{c}) The binding energies $E_{\rm b} = (E_\mathrm{2h} - E_\mathrm{0h}) - 2 (E_\mathrm{1h} - E_\mathrm{0h})$, computed from $n$-hole ground-state energies $E_{n\mathrm{h}}$, approximately collapse onto one curve.
    They are well described by the analytical two-channel theory (solid green), which captures an emergent Feshbach resonance and approaches the closed channel $\mathrm{(cc)}$ energy (dashed green) below the $\mathrm{(sc)}$ continuum (hatched) when $V< 4 t'$. 
    The upper-right gray region in (a) indicates unbound dopants ($E_\mathrm{b} > 0$). DMRG data are for $8\times8$ open-boundary $t$-$t'$-$J$-$V$ systems.
}
\label{fig_crossover}
\end{figure*}

The short coherence length motivates a microscopic perspective on pairing: we investigate the structure of individual pairs from which a superconducting state may emerge.
Focusing primarily on the two-hole sector, we resolve the pair wave function in real and momentum space.
The crossover manifests itself in a qualitative reorganization of the momentum-space structure, accompanied by a pronounced change in pair size from extended to tightly bound pairs, see Fig.~\ref{fig_crossover}(a).
Remarkably, this behavior is governed by the combined parameter $V-4 t'$, see Fig.~\ref{fig_crossover}(b).
Our analytical theory explains the crossover through the relative energetics of two distinct pairing channels.

The first channel consists of two magnetic polarons, each formed by an individual dopant~\cite{Kane1989-MotionSingleHole, Sachdev1989-HoleMotionQuantum, Bermes2024-MagneticPolaronsLinear} and described as a confined spinon-chargon $\mathrm{(sc)}$ composite~\cite{Beran1996-EvidenceCompositeNature,Grusdt2018-PartonTheoryMagnetic,Bohrdt2020-PartonTheoryAngleresolved}.
The second channel comprises a deeply bound dopant pair with bipolaron character~\cite{Shraiman1988-TwoparticleExcitationsAntiferromagnetic, Dimashko1993,Bohrdt2023-DichotomyHeavyLight}, described as a confined chargon-chargon $\mathrm{(cc)}$ composite~\cite{Grusdt2023-PairingHolesConfining}.
Without inter-channel coupling, the spectrum contains a two-polaron scattering continuum and a discrete $\mathrm{(cc)}$ bound state (Fig.~\ref{fig_crossover}(c)). 
Coupling these sectors~\cite{Homeier2025-FeshbachHypothesisHighTc,Homeier2024-ScatteringTheoryMesonsa} gives rise to an emergent Feshbach resonance~\cite{Feshbach1958}, associated with the crossover from a weakly bound two-polaron pair, $\mathrm{(sc)}^2$, to a tightly bound $\mathrm{(cc)}$ pair. 
The resonance manifests itself in the binding energy, which our analytical theory captures quantitatively; see Fig.~\ref{fig_crossover}(c).

Notably, the cuprate-relevant parameter window $|t'/t| \lesssim 0.2$,  $|V/t| \lesssim 1$ lies directly around the emergent resonance identified here.
In particular, the vanilla $t$-$J$ and Hubbard models at $t'=V=0$ lie near the boundary between the two pairing regimes. This suggests that the emergent resonance provides an organizing principle for their low-energy pairing physics. 
The two-channel theory further predicts a BCS-BEC crossover at low but finite doping, tunable by $t'$ or $V$, with hole-doped cuprate parameters tending towards the BCS side.
Our NQS calculations at finite doping are consistent with this picture and suggest that increasing doping may provide an alternative route through the crossover.
\\

\noindent \textbf{Beyond the vanilla $\bm{t}$-$\bm{J}$ and Hubbard models}\\
We begin our microscopic analysis of the pair wave function with the vanilla $t$-$J$ or Hubbard Hamiltonian $\hat{H}_0$.
To explore the crossover, we introduce diagonal hopping $t'$ and nearest-neighbor interactions $V$, whose competing effects favor opposite pairing regimes in Fig.~\ref{fig_crossover}(a).
We use
\begin{equation}
    \hat{H}= \hat{H}_0 
    - t' \sum_{\mathclap{\langle \langle \bm{i}, \bm{j} \rangle \rangle, \sigma}} \: (\Tilde{c}^\dagger_{\bm{i}, \sigma} \Tilde{c}_{\bm{j}, \sigma} + \mathrm{H.c.}) \ 
    +V \sum_{\mathclap{\langle \bm{i}, \bm{j} \rangle}} \: \hat{n}_{\bm{i}} \hat{n}_{\bm{j}},
\end{equation}
where $\langle \bm{i}, \bm{j} \rangle$ and $\langle \langle \bm{i}, \bm{j} \rangle \rangle$ denote nearest- and diagonal next-nearest neighbors, respectively. Here, $\hat{n}_{\mathbf{i}}=\sum_\sigma\hat{n}_{\mathbf{i},\sigma}$ is the local number operator, and $\Tilde{c}^\dagger_{\bm{i}, \sigma}$ creates a fermion with spin $\sigma$ at site $\bm{i} = (x, y)$.
For the Hubbard model, $\Tilde{c}^\dagger_{\bm{i}, \sigma}=\hat{c}^\dagger_{\mathbf{i}, \sigma}$, whereas in the $t$-$J$ model, double occupancy is excluded by the projection $\Tilde{c}^\dagger_{\mathbf{i}, \sigma} = \hat{c}^\dagger_{\mathbf{i}, \sigma} ( 1 - \hat{n}_{\mathbf{i}, - \sigma})$.

Motivated by the short coherence length of Cooper pairs, using DMRG we primarily study the two-hole sector, $N^{\rm h}=2$, where the microscopic structure of the pair can be isolated directly.
NQS simulations at finite doping provide evidence that the resulting physical picture persists beyond the two-hole limit.
We consider both the Hubbard model with strong on-site repulsion $U=8t$ and the $t$-$J$ model with spin exchange $J=0.5t$, using parameters representative of cuprates~\cite{Hybertsen1989-CalculationCoulombinteractionParameters, Dagotto1994-CorrelatedElectronsHightemperature}. 
The same crossover physics and mechanisms apply in both models, as explicitly demonstrated in the supplementary materials (SM), Sec.~\ref{suppsec:Fermi-Hubbard}, where the full Hamiltonians $\hat{H}_\mathrm{FH}$ and $\hat{H}_{t\myphen J}$ are specified.
Throughout, we consider $C_4$-symmetric $L \times L$ systems.

We study both hole- and electron-doped regimes, with particular emphasis on $t' \approx - 0.2 t$~\cite{Andersen1995-LDAEnergyBands, Hirayama2018-InitioEffectiveHamiltonians}. Electron doping is represented by reversing the sign of $t'$ in our hole-doped calculations~\cite{Auerbach1994-InteractingElectronsQuantum}.
We consider nearest-neighbor interactions in the range $-4  t \leq V \leq 4  t$, encompassing estimates for both screened Coulomb repulsion, $V \approx 1.25t$~\cite{Emery1999-LocalElectronicStructure, Ogata2008-TJModelOxide}, and the effective attractive interactions recently inferred for cuprate ladders, $V  \approx - t$~\cite{Padma2025-BeyondHubbardPairingCupratea, Scheie2025-CooperPairLocalizationMagneticb, Lange2026-EffectiveModelsLowdimensionalb}.
\\

\begin{figure}[t!!]
\centering
\includegraphics[width=\linewidth]{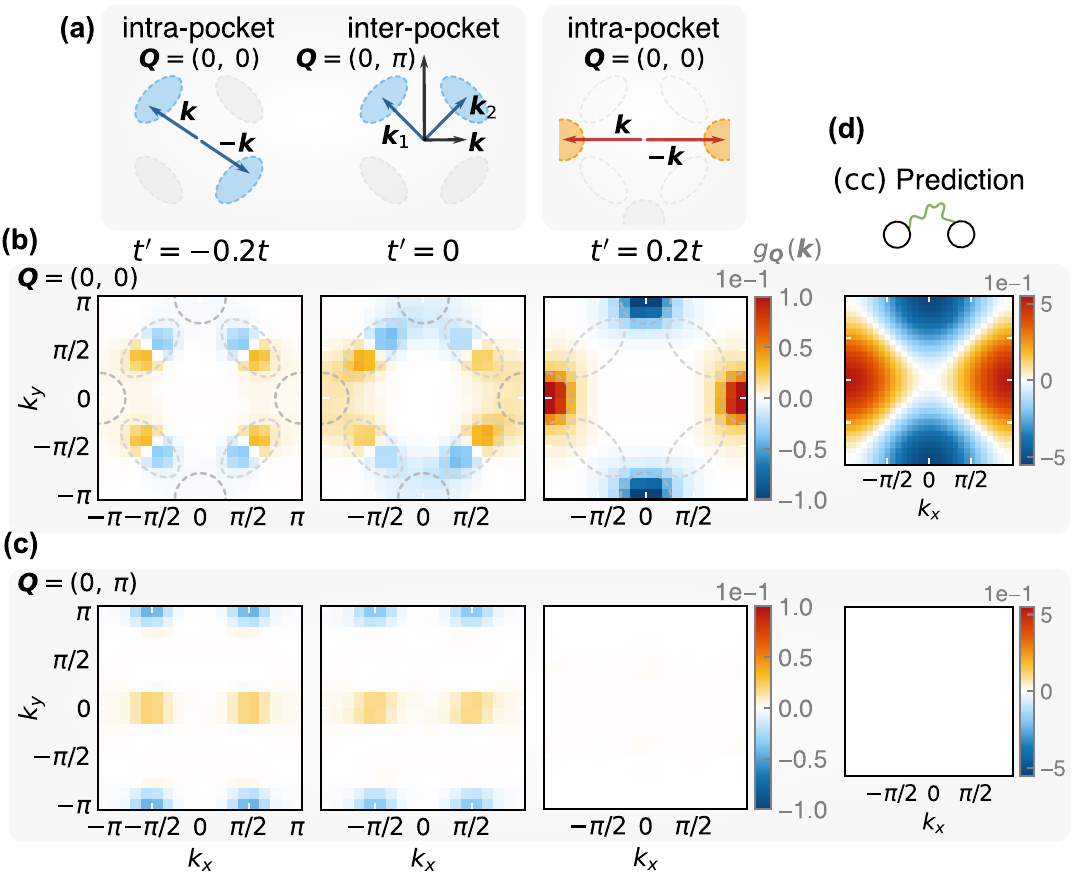}
\caption{
    \textbf{Momentum space structure of hole pairs across the $\bm{t'}$-tuned crossover.}
    The pairing amplitude evaluated in momentum space, $g_{\bm{Q}}(\bm{k})$, directly reveals a qualitative change in the two-dopant ground state.
    As $t'$ is varied, different pairing contributions, illustrated in (\textbf{a}), become relevant.
    These contributions are distinguished by their c.o.m. momenta $\bm{Q}=(0, \: 0)$ in (\textbf{b}) or $\bm{Q} = (0, \: \pi)$ in (\textbf{c}).
    We find no meaningful weight outside these and symmetry-related $\bm{Q}$ sectors; see SM Sec.~\ref{suppsec:g_k_k_prime}.
    On the hole-doped side ($t'=-0.2 t$), both intra- (b) and inter-pocket (c) pairing appear.
    Pairing is concentrated in the nodal region, where hole pockets form.
    With increasing $t'$, we observe a qualitative reconfiguration: Inter-pocket pairing disappears (c) and intra-pocket pairing is concentrated in the anti-nodal region (b).
    (\textbf{d}) The structure on the electron-doped side ($t'=0.2 t$) agrees with predictions for the $(\mathrm{cc})$ pair.
    Throughout, the sign structure of the intra-pocket pairing amplitude reveals the $d_{x^2-y^2}$ symmetry of the pairs.
    The data in (b,c) are obtained from DMRG simulations of an $8\times8$ Hubbard system.
    We find the same qualitative behavior in the $t$-$J$ case, see SM Sec.~\ref{suppsec:Fermi-Hubbard}.
}
\label{fig_k_space}
\end{figure}

\noindent \textbf{Pairing crossover in momentum space}\\
We now analyze pairing in momentum space.
Although the $d_{x^2-y^2}$ pairing symmetry persists throughout the crossover, the momentum-space structure of the pair undergoes a qualitative reorganization that complements its evolution in real space shown in Fig.~\ref{fig_crossover}(a,b).

The momentum-space pair wave function, or pairing amplitude, is characterized by its center-of-mass (c.o.m.) momentum $\bm{Q}=\bm{k}_1 + \bm{k}_2$ and relative momentum $\bm{k}_1-\bm{k}_2 = 2 \bm{k}$. 
From the real-space pairing amplitude, $\langle \mathrm{0h} | \hat{\Delta}^{\dagger(s)}_{\bm{ij}} | \mathrm{2h} \rangle$, directly accessible from the DMRG ground states, we obtain its momentum-space representation by Fourier transformation
\begin{equation}
    g_{\bm{Q}}(\bm{k}) = \sum_{\bm{ij}} e^{i \bm{Q} \cdot (\bm{i} + \bm{j})/2} e^{i \bm{k} \cdot (\bm{i} - \bm{j})} \langle \mathrm{0h} | \hat{\Delta}^{\dagger(s)}_{\bm{ij}} | \mathrm{2h} \rangle \ .
\end{equation}
Here, $|n{\rm h}\rangle$ denotes the ground state with $N^{\rm h}=n$ holes and $\hat{\Delta}^{\dagger(s)}_{\bm{ij}} =(\Tilde{c}^\dagger_{\bm{i} \uparrow} \Tilde{c}^\dagger_{\bm{j} \downarrow} - \Tilde{c}^\dagger_{\bm{i} \downarrow} \Tilde{c}^\dagger_{\bm{j} \uparrow})/2$ creates a spin-singlet pair.
We rule out the possibility of a competing triplet pairing instability in our parameter range; see SM Sec.~\ref{suppsec:Triplet}.

In Fig.~\ref{fig_k_space}, we analyze $g_{\bm{Q}}(\bm{k})$ as a function of $t'$.
On the hole-doped side, the pairing amplitude is concentrated around the nodal point, $\bm{k}=(\pi/2,\pi/2)$. 
This is consistent with the single-hole dispersion, whose minima near the nodal points give rise to magnetic-polaron hole pockets at finite doping~\cite{Kane1989-MotionSingleHole, Sachdev1989-HoleMotionQuantum, Bermes2024-MagneticPolaronsLinear}.
The sign change of $g_{\bm{Q}=\bm{0}}(\bm{k})$ across the diagonals reflects the pair's $d_{x^2-y^2}$ symmetry. 

A striking feature of the hole-doped side is the presence of both sizable intra-pocket contributions at $\bm{Q} = (0, \: 0)$ and inter-pocket contributions at $\bm{Q} = (0, \: \pi)$. 
This indicates momentum-space pairing between individual holes near the nodal regions, reminiscent of Cooper pairing in a BCS state.
The open boundaries of our $8 \times 8$ system break translational symmetry, allowing near-degenerate components with different c.o.m. momenta $\bm{Q}$ to contribute to the ground state.
We confirm this interpretation in SM Sec.~\ref{suppsec:g_k_k_prime} by analyzing $g(\bm{k}_1, \: \bm{k}_2)$ in terms of hole momenta $\bm{k}_1$, $\bm{k}_2$.

As $t'$ is increased, the momentum-space structure of the pair changes qualitatively.
Inter-pocket contributions are progressively suppressed and become negligible on the electron-doped side ($t'=0.2 t$), where intra-pocket pairing dominates.
The disappearance of inter-pocket pairing constitutes the clearest momentum-space signature of the crossover.
In addition, while the $d_{x^2-y^2}$ symmetry is preserved, the pairing weight shifts from the nodal to the anti-nodal region around $\bm{k} = (\pi, 0)$. 
This is consistent with a shift of the hole pockets to the anti-node on the electron-doped side~\cite{Wells1995-$E$RelationsManya, Armitage2002-DopingDependence$mathitn$Type, Gooding1994-ExactdiagonalizationDemonstrationIncommensurability}; see also SM Sec.~\ref{suppsec:Fermi-Hubbard}.
\\

\begin{figure*}[t!!]
\centering
\includegraphics[width=\textwidth]{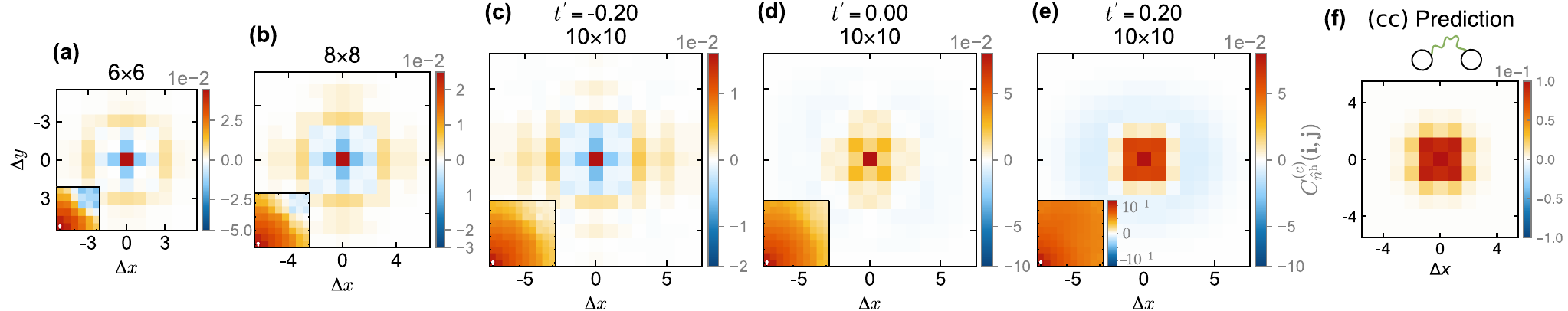}
\caption{\textbf{Real-space structure of pairs across the $\bm{t'}$-tuned crossover.} 
    Connected hole-hole correlations $C^{(c)}_{\hat{n}^h}(\bm{i}, \bm{j})$ in the $t$-$t'$-$J$ model reveal the microscopic pairing structure as a function of the relative displacement $\bm{i}-\bm{j} = (\Delta x, \Delta y)$ between the two dopants.
    The reference site $\bm{i}$ is averaged over bulk sites ($1 < i_{x/y} < L$). 
    On the hole-doped side, (\textbf{a}-\textbf{c}), the extended-pair structure remains robust with increasing system size.
    As $t'$ is increased (\textbf{d}-\textbf{e}), the dopants form tightly bound pairs on the electron-doped side ($t'=0.2t$) with strong positive nearest- and next-nearest-neighbor correlations, consistent with predictions for $(\mathrm{cc})$ pairs (\textbf{f}).
    Insets in (a-e) show the staggered spin correlations $C_{\hat{S}^z}(\bm{i}_0, \bm{j}) = (-1)^{(j_x-i_{0x}) + (j_y-i_{0y})} \langle \hat{S}^z_{\bm{i}_0} \hat{S}^z_{\bm{j}} \rangle$ on a semi-logarithmic scale, relative to the reference site $\bm{i}_0$ in the bottom-left corner of the lattice.
    For the $10 \times 10$ systems (c-e), the spin correlations show no evidence of a N\'eel domain wall extending across the system.
}
\label{fig_real_space_scan_size}
\end{figure*}

\noindent \textbf{Pairing crossover in real space}\\
We further characterize the microscopic pairing structure in real space through connected hole-hole correlations,
\begin{equation}
    C^{(c)}_{\hat{n}^\mathrm{h}}(\bm{i}, \bm{j}) = 
    \langle \hat{n}^\mathrm{h}_{\bm{i}} \hat{n}^\mathrm{h}_{\bm{j}} \rangle
    - \frac{N^\mathrm{h} - 1}{N^\mathrm{h}} \langle \hat{n}^\mathrm{h}_{\bm{i}} \rangle \langle \hat{n}^\mathrm{h}_{\bm{j}} \rangle,
    \label{eq:connected_correlator}
\end{equation}
which we evaluate as a function of the relative displacement $\bm{d}=\bm{i} - \bm{j}$. 
The prefactor $(N^{\rm h}-1)/N^{\rm h}$ corrects for the finite number of holes~\cite{Blatz2025-TwoDopantOriginCompeting}. 
Fig.~\ref{fig_real_space_scan_size} shows the resulting spatial pairing correlations in the $t$-$J$ model, without doublon-hole fluctuations.
The recovery of $C_4$ symmetry, which is not explicitly imposed, provides a useful check of DMRG convergence (see SM Sec.~\ref{suppsec:DMRG}).

On the hole-doped side ($t'=-0.2 t$), we identify an extended-pair configuration with positive correlations only at separations $d\geq 3$.
This structure remains robust as the system size increases from $6 \times 6$ to $10 \times 10$, see Fig.~\ref{fig_real_space_scan_size}(a-c).
On the electron-doped side ($t'=0.2 t$) positive correlations are found only for short distances $d<3$, see Fig.~\ref{fig_real_space_scan_size}(e). This qualitatively distinct pairing structure is characteristic of tightly bound pairs. 

The insets in Fig.~\ref{fig_real_space_scan_size}(a-e) show staggered spin-spin correlations, probing AFM order.
We find that tightly bound pairs only weakly modify the AFM background.
Extended pairs, by contrast, suppress spin correlations, with a uniform N\'eel pattern recovered only for the largest $10\times10$ system.
For smaller systems, the antiphase N\'eel pattern across the diagonal indicates a tendency toward spin-charge stripe formation.
These features are consistent with the asymmetry of the cuprate phase diagram, where AFM order persists to significantly higher doping on the electron-doped side~\cite{Damascelli2003-AngleresolvedPhotoemissionStudies}, while stripe instabilities are more prevalent in hole-doped cuprates~\cite{Armitage2010,Huang2017}.

Together, the momentum- and real-space results point to an interplay between two distinct microscopic pairing configurations underlying the crossover.
Remarkably, varying $V$ produces nearly the same evolution as varying $t'$, confirming that the crossover is largely governed by the combined parameter $V-4t'$, see Fig.~\ref{fig_crossover}(b) and SM Sec.~\ref{suppsec:tuning_parameter}.
For the minimal case of two dopants on a single $2\times2$ plaquette~\cite{White1997-HolePairStructures}, we derive this result analytically in SM Sec.~\ref{suppsec:2x2}.
We now turn to the microscopic mechanism underlying this crossover.

\noindent\textbf{Two-channel resonance scenario}\\
We begin with the tightly bound regime, where the small pair size points to a real-space pairing mechanism.
We identify this mechanism with chargon-chargon $\mathrm{(cc)}$ pairing, in which the dopants are bound by a confining string of displaced spins~\cite{Shraiman1988-TwoparticleExcitationsAntiferromagnetic, Dimashko1993,Bohrdt2023-DichotomyHeavyLight,Grusdt2023-PairingHolesConfining}.
As one hole retraces the string created by the other, the pair propagates coherently through the AFM background, while only weakly disturbing the spin sector.
A truncated string basis~\cite{Homeier2024-ScatteringTheoryMesonsa} (see SM Sec.~\ref{suppsec:trunc-bas}) provides a quantitative description of tightly bound $(\mathrm{cc})$ pairs.

The $(\mathrm{cc})$ ground state accurately describes the momentum-space structure of tightly bound pairs (Fig.~\ref{fig_k_space}). Its dispersion minimum lies at $\bm{Q}=0$ for $V-4t' \lesssim 0$, explaining the suppression of pairing contributions at $\bm{Q}=(0,\pi)$.
Even closer quantitative agreement between DMRG and the $(\mathrm{cc})$ prediction is obtained for the $t$-$J$ model, due to the absence of virtual doublon-hole fluctuations, see SM Sec.~\ref{suppsec:Fermi-Hubbard}. 
Here, the $(\mathrm{cc})$ state accurately describes the spatial structure (Fig.~\ref{fig_real_space_scan_size}(e,f)) and the evolution of the pair size (Fig.~\ref{fig_crossover}(b)) in the tightly bound regime. This agreement is obtained without adjustable parameters in the $(\mathrm{cc})$ model.

For increasingly negative $V-4t'$, the binding energy approaches the $(\mathrm{cc})$ prediction (dashed line in Fig.~\ref{fig_crossover}(c)). Since the binding energy involves both one- and two-dopant sectors, we determine their relative energy offset using an independent theoretical spectroscopy study~\cite{Bermes2026-TwochannelPhysicsLightly} (SM Sec.~\ref{suppsec:2-channel}).
As the bare $(\mathrm{cc})$ energy approaches the two-polaron continuum, inter-channel coupling becomes important and the single-channel description breaks down. We predict this to be the case when $V \gtrsim 4t'$, see Fig.~\ref{fig_crossover}(c). Therefore $V \approx 4t'$ marks the entrance into the extended-pair regime, which coincides with the location of the crossover and the breakdown of the $(\mathrm{cc})$ description (Fig.~\ref{fig_crossover}(b,c)).

A unified description of the crossover is obtained by including the $(\mathrm{sc})$ channel.
We argue that extended pairs are formed by weakly bound magnetic polarons, each consisting of a dopant bound to a spinon by a confining string of displaced spins~\cite{Beran1996-EvidenceCompositeNature,Grusdt2018-PartonTheoryMagnetic,Bohrdt2020-PartonTheoryAngleresolved, Manousakis2007-StringExcitationsHole}.
Spin fluctuations mediate recombination between the two channels,
\begin{equation}
    {\rm (sc)}+{\rm (sc)} \rightleftharpoons {\rm (cc)},
    \label{eqRecombination}
\end{equation}
giving rise to an emergent resonance~\cite{Homeier2025-FeshbachHypothesisHighTc}.
This microscopic picture is captured quantitatively by a two-channel theory, integrating the truncated basis approach~\cite{Homeier2024-ScatteringTheoryMesonsa,Bermes2024-MagneticPolaronsLinear} into a field-theoretic framework~\cite{Bermes2026-TwochannelPhysicsLightly}, see SM Sec.~\ref{suppsec:2-channel}. 

The two-channel picture naturally explains the momentum-space structure of the pairs: In the extended-pair regime, magnetic polarons occupy momenta near their dispersion minima at ${\bm k}=(\pm\pi/2,\pm \pi/2)$, where the pairing amplitude is concentrated.
Approaching the crossover, the energy detuning between the two channels decreases (Fig.~\ref{fig_crossover}(c)). This enables near-resonant recombination, converting two $(\mathrm{sc})$ quasiparticles with momenta ${\bm k}_1$ and ${\bm k}_2$ into one $(\mathrm{cc})$ with ${\bm Q}={\bm k}_1 + {\bm k}_2$, see Eq.~\eqref{eqRecombination}. This process mediates BCS-type interactions with $d_{x^2-y^2}$ symmetry between magnetic polarons~\cite{Homeier2025-FeshbachHypothesisHighTc}. Since both ${\bm Q}=(0,0)$ and ${\bm Q}=(0,\pi)$ contribute, intra- and inter-pocket pairing coexist, in agreement with the momentum-space pairing amplitude in Fig.~\ref{fig_k_space}.

The binding energy provides a quantitative test of the two-channel theory. In two dimensions, the effective attraction mediated by the $(\mathrm{cc})$ channel supports weakly bound magnetic-polaron pairs even in the extended-pair regime. Upon tuning across the Feshbach resonance, the paired ground state continuously evolves into the much more deeply bound $(\mathrm{cc})$ state. The associated two-channel prediction for the binding energy agrees quantitatively with our DMRG results throughout the crossover; see Fig.~\ref{fig_crossover}(c) (solid line).

The two-channel theory thus unifies the extended magnetic-polaron pairs and tightly bound $(\mathrm{cc})$ pairs within a single microscopic description of the two-dopant sector. The same microscopic theory naturally extends to low but finite doping, where it predicts a BCS-BEC crossover controlled by the combined parameter $V-4 t'$.
We next present numerical evidence for a crossover between distinct pairing channels at finite doping, revealed by a change in the dominant spin-charge correlations.
\\

\noindent \textbf{Finite doping and polaronic cloud}\\
We test our microscopic picture of pairing developed above at finite doping.
This is enabled by significant recent progress of large-scale neural quantum state (NQS) simulations~\cite{Roth2025-SuperconductivityTwodimensionalHubbard}, see SM Sec.~\ref{suppsec:NQS}.
However, the observables used in the two-hole sector become increasingly difficult to access at finite doping: real-space charge correlations lose sensitivity once the pair size exceeds the typical interparticle spacing, the momentum-space pair wave function is difficult to extract directly, and binding energies become challenging to converge reliably. We therefore identify an alternative microscopic observable that retains sensitivity to the pairing crossover at finite doping.

\begin{figure}[t!!]
\centering
\includegraphics[width=\linewidth]{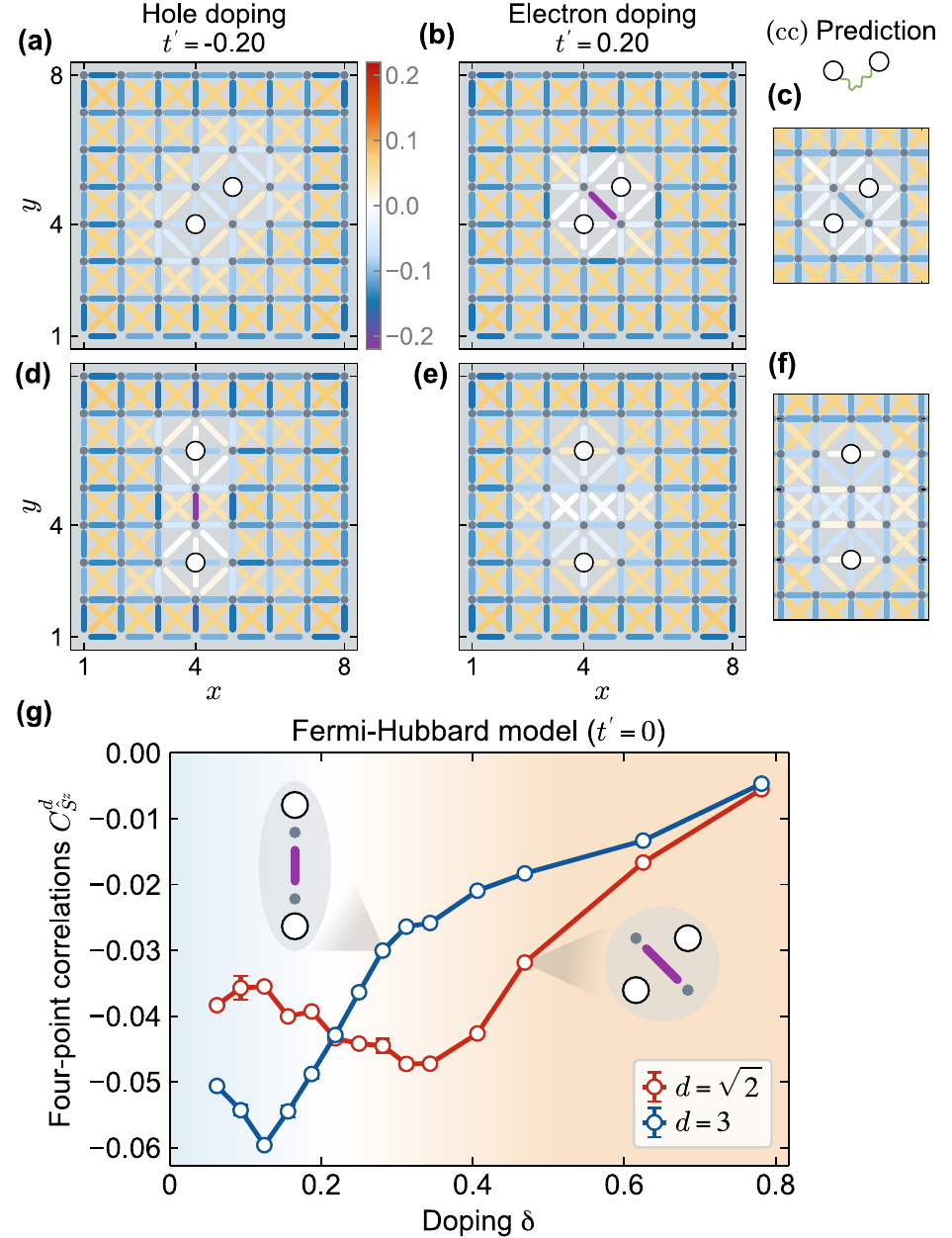}
\caption{\textbf{Signatures of doping-tuned crossover from polaronic cloud.}
    The pairing crossover leaves a direct fingerprint in the four-point spin-charge correlator $C_{\hat{S}^z}$ characterizing the polaronic dressing cloud of a given pair configuration with dopants at sites $\bm{i}$, $\bm{j}$.
    We first compute $C_{\hat{S}^z}$ for $N^{\rm h}=2$ dopants using DMRG in the $t$-$t'$-$J$ model in an $8 \times 8$ system with OBCs, for charge configurations characteristic of tightly bound (\textbf{a}, \textbf{b}) and extended pairs (\textbf{d}, \textbf{e}). The pairing crossover is reflected by a shift of the bond with the strongest AFM correlations between the dopants, from straight (hole-doped side, d) to diagonal (electron-doped side, b).
    Comparison with the $(\mathrm{cc})$ model (\textbf{c}, \textbf{f}) yields qualitative agreement on the electron doped side only. 
    (\textbf{g}) We compute the same correlator $C_{\hat{S}^z}$ on the respective bonds / dopant configurations (see illustrations) using NQS at finite doping $\delta$ in the vanilla Hubbard model at $t'=0$ with periodic boundaries in both directions. The same characteristic switch of the bond with the strongest AFM correlations now occurs as a function of doping, suggesting that doping tunes the system through a crossover between different pairing regimes.
}
\label{fig_extended_pair}
\end{figure}

Instead of probing pairs directly, we probe their accompanying polaronic dressing cloud characterized by its combined charge and spin structure~\cite{Koepsell2019-ImagingMagneticPolarons}.
This is achieved by analyzing the higher-order correlator, 
\begin{align}
    C_{\hat{S}^z}(\bm{m}, \bm{n} | \bm{i}, \bm{j}) = 
    \frac{
    \langle
    \hat{n}^\mathrm{h}_{\bm{i}}
    \hat{n}^\mathrm{h}_{\bm{j}}
    \hat{S}^\mathrm{z}_{\bm{m}}
    \hat{S}^\mathrm{z}_{\bm{n}}
    \rangle
    }{
    \langle
    \hat{n}^\mathrm{h}_{\bm{i}}
    \hat{n}^\mathrm{h}_{\bm{j}}
    \rangle
    } \ ,
    \label{eq:FourpointCorr}
\end{align}
describing spin correlations conditioned on finding a pair of dopants at sites $\bm{i}, \bm{j}$. Experimentally, $C_{\hat{S}^z}$ is directly accessible at arbitrary dopings in neutral atom quantum simulators~\cite{Koepsell2021-MicroscopicEvolutionDoped}.
Numerically, this avoids reconstructing the full pair wave function while retaining direct sensitivity to the underlying pairing mechanism.

To establish how $C_{\hat{S}^z}$ reflects the crossover, we first analyze the two-dopant sector. In Fig.~\ref{fig_extended_pair}(a,b), we show the four-point correlator for dopants in a diagonal configuration, characteristic of tightly bound pairs on the electron doped side.
In this regime, strong AFM correlations are found in $C_{\hat{S}^z}$ along the crossing diagonal bond; see Fig.~\ref{fig_extended_pair}(b).
This is in qualitative agreement with predictions by the $(\mathrm{cc})$ model, shown in Fig.~\ref{fig_extended_pair}(c), but in stark contrast to the suppressed diagonal spin correlations on the hole doped side; see Fig.~\ref{fig_extended_pair}(a).
The opposite trend is found for dopants in the distance-$3$ configuration, characteristic of extended pairs.
Here, conversely, strong AFM correlations are obtained on the hole-doped side along the bond between the dopants, shown in Fig.~\ref{fig_extended_pair}(d), while the same bond shows suppressed correlations on the electron-doped side; see Fig.~\ref{fig_extended_pair}(e).
The latter is again in agreement with $(\mathrm{cc})$ predictions, displayed in Fig.~\ref{fig_extended_pair}(f).

The finite-doping simulations reveal the same qualitative reorganization of the polaronic cloud that characterizes the two-dopant crossover. Fig.~\ref{fig_extended_pair}(g) shows the doping evolution of the four-point correlator in the vanilla Hubbard model at $t'=0$, computed by NQS. The extended-pair signature remains dominant below $\delta \lesssim 20 \%$. At higher doping, the relative strength of the correlations reverses, with the diagonal correlations associated with tightly bound pairs becoming dominant. The same crossover in the polaronic cloud, although less pronounced, is found for the $t$-$t'$-$J$ model on the hole-doped side, see SM Sec.~\ref{suppsec:finite_doping}.

These results have two important implications. First, the robustness of the polaronic clouds at low doping suggests that the microscopic two-channel picture remains valid beyond the $N^{\rm h}=2$ dopant limit discussed previously. Second, the doping-driven crossover suggests that doping itself may tune the system through the pairing regimes associated with the emergent resonance.

\noindent \textbf{Discussion}\\
In this work, we have taken a microscopic perspective on pairing in canonical models of high-$T_\mathrm{c}$ superconductivity by focusing on the internal structure of the pair wave function rather than only its $d_{x^2-y^2}$ symmetry. Whereas most numerical studies begin from many-body ground states at finite doping and seek to infer their pairing properties, we have followed the opposite route by first establishing the microscopic principles governing an individual pair. This approach reveals a previously unrecognized crossover associated with a qualitative reorganization of the pair wave function. At the microscopic level, we find that the low-energy Hilbert space naturally separates into subspaces, representing two qualitatively distinct pairing channels whose resonant coupling governs the crossover. We therefore propose that the emergent resonance identified here provides the organizing principle for low-energy pairing physics in Hubbard and $t$-$J$ models. 

The most unexpected consequence of our work is not the existence of the resonance itself, but the location of the Hubbard and $t$-$J$ models in its immediate vicinity. We identify the same qualitative signatures in both classes of microscopic models, suggesting that this proximity is an intrinsic feature rather than a model-specific coincidence. Together, these observations invite a new perspective on canonical models of high-$T_\mathrm{c}$ superconductivity. Rather than representing generic strong-coupling behavior, they appear to occupy a special region of parameter space organized by an emergent pairing resonance. This raises the possibility that much of the low-energy pairing physics at finite doping is already encoded in the microscopic organization revealed in the two-dopant sector.

Our microscopic picture naturally suggests a new perspective on the finite-doping phase diagram of Hubbard and $t$-$J$ models. First, proximity to the emergent pairing resonance suggests a close connection of the underdoped superconductor and its non-BCS characteristics~\cite{Loram1994-ElectronicSpecificHeat} to the near-resonant interactions predicted by our two-channel picture. This microscopic picture also provides a natural explanation for signatures of preformed pairs in the pseudogap phase~\cite{Corson1999-VanishingPhaseCoherence, Stajic2003-CupratePseudogapCompeting, Bergeal2008-PairingFluctuationsPseudogap, Niu2024-EquivalencePseudogapPairing}, which may be enhanced near resonance. Second, although the microscopic structure underlying the stripe phase goes beyond the scope of the two-channel model discussed here, recent work suggests a pronounced tendency towards stripe formation on the hole-doped side (see~\cite{Blatz2026-LargeIsolatedStripes} and references therein), where stripes are found to be assembled from extended pair configurations~\cite{Blatz2025-TwoDopantOriginCompeting}. The latter work further linked the disappearance of the N\'eel domain wall on the electron-doped side, associated with stripe formation, with the appearance of tightly bound hole pairs. This suggests that the emergent resonance identified here may also govern the competition of pairing and stripe formation identified as a central feature in Hubbard and $t$-$J$ models at finite doping~\cite{Corboz2014-CompetingStates$t$$J$,Qin2020-AbsenceSuperconductivityPure,Jiang2025-CompetitionChargedensitywaveSuperconducting,Roth2025-SuperconductivityTwodimensionalHubbard,Gu2025-SolvingHubbardModel}. One may even speculate that the unusually close energetic proximity of stripe and superconducting phases reflects the emergent resonance between the two underlying pairing channels, each favoring a different form of macroscopic order. 

An intriguing experimental parallel comes from recent ARPES studies reporting signatures of a doping-driven BCS-BEC crossover in cuprates~\cite{Jeong2026-BCSBECCrossoverDriven}. Notably, the observed direction of the crossover (from BCS to BEC with increasing doping) deviates from prior expectations (BEC to BCS)~\cite{Chen2005-BCSBECCrossover}, while agreeing with our results. 
Our microscopic picture can be tested by leveraging recent advances in quantum simulation~\cite{Xu2025-NeutralatomHubbardQuantum} and computational approaches for strongly correlated many-body systems~\cite{Zheng2017-StripeOrderUnderdoped, Schafer2021-TrackingFootprintsSpin, Xu2024-CoexistenceSuperconductivityPartially, Simkovic2024-OriginFatePseudogap, Jiang2025-CompetitionChargedensitywaveSuperconducting}. Using these tools, we propose to search for the $t'$-tuned BCS-BEC crossover that we predict at finite doping. A first step will be the measurement of the polaronic dressing cloud and its dependence on $t'$ and doping, in quantum gas microscopes~\cite{Koepsell2021-MicroscopicEvolutionDoped}.
Ultimately, the goal should be to determine theoretically the maximally achievable superconducting $T_\mathrm{c}$ from our microscopic picture, and compare this prediction to real materials.
Establishing the role of the emergent pairing resonance at finite doping may therefore provide a new route toward uncovering the microscopic principles governing high-$T_\mathrm{c}$ superconductivity.
\\
\\
\textbf{Acknowledgments}\\
We are very grateful to L. Barbiero, I. Bloch, E. Demler, M. Greiner, T. J. Harris, L. Homeier, T. Kondo, P. Preiss, and H. Schlömer for fruitful discussions and insights.
This research was funded by the Deutsche Forschungsgemeinschaft (DFG, German Research Foundation) under Germany’s Excellence Strategy—EXC-2111—390814868, and through QNNECT (Grant No. 572787055), as well as by the European Research Council (ERC) under the European Union’s Horizon 2020 research and innovation programme (grant agreement number 948141)
ERC Starting Grant SimUcQuam, and ERC Starting Grant QuaQuaMA (Grant No. 101217531).
The work was supported by grant INST 86/1885-1 FUGG of the German Research Foundation (DFG).
\\
\\
\textbf{Author Contributions}\\
T.B., P.B., and H.L. performed the respective DMRG, truncated-basis, and NQS calculations and analyzed the corresponding data.
U.S., F.G., and A.B. supervised the research.
All authors contributed to the interpretation of the results and to the writing of the manuscript.
\\
\\
\textbf{Competing Interests}\\
The authors declare no competing interests.
\\
\\
\textbf{Data Availability}\\
The data presented in the figures of the main text are available at \url{https://github.com/TizianBlatz/pairing_in_high_Tc}.

\FloatBarrier
\clearpage
\appendix
\section{Comparing the Hubbard and $\bm{t}$-$\bm{J}$ Models}
\label{suppsec:Fermi-Hubbard}
An important point of our study is that the two-dopant resonance mechanism we establish is common to both the $t$-$J$ and Hubbard models.
These two models are the most prolific microscopic single-band approaches to cuprates~\cite{Anderson1987-ResonatingValenceBond, Zhang1988-EffectiveHamiltonianSuperconducting}, but there is active debate about potential discrepancies between their superconducting properties~\cite{Jiang2021-GroundstatePhaseDiagram, Jiang2022-PairingProperties$ttextensurematht^ensuremathtextensurematht^ensuremathtextensuremathJ$, Lu2024-EmergentSuperconductivityCompeting, Xu2024-CoexistenceSuperconductivityPartially}.

We investigate the effects of $t'$ and $V$ terms on the models' ground-state properties, giving rise to the extended Fermi-Hubbard Hamiltonian
\begin{align}
\begin{split}
    \hat{H}_\mathrm{FH} =
    &- t \sum_{\mathclap{\langle \bm{i}, \bm{j} \rangle, \sigma}} \: (\hat{c}^\dagger_{\bm{i}, \sigma} \hat{c}_{\bm{j}, \sigma} + \mathrm{H.c.})
    - t' \sum_{\mathclap{\langle \langle \bm{i}, \bm{j} \rangle \rangle, \sigma}} \: (\hat{c}^\dagger_{\bm{i}, \sigma} \hat{c}_{\bm{j}, \sigma} + \mathrm{H.c.}) \\
    &+ U \sum_{\bm{i}} \hat{n}_{\bm{i} \uparrow} \hat{n}_{\bm{i} \downarrow}
    + V \sum_{\mathclap{\langle \bm{i}, \bm{j} \rangle}} \: \hat{n}_{\bm{i}} \hat{n}_{\bm{j}}
    \ ,
\end{split}
\label{eq:Fermi-Hubbard}
\end{align}
and the closely related $t$-$t'$-$J$-$V$ model
\begin{multline}
    \hat{H}_{t \myphen J}= 
    - t \sum_{\mathclap{\langle \bm{i}, \bm{j} \rangle, \sigma}} \: (\Tilde{c}^\dagger_{\bm{i}, \sigma} \Tilde{c}_{\bm{j}, \sigma} + \mathrm{H.c.})
    - t' \sum_{\mathclap{\langle \langle \bm{i}, \bm{j} \rangle \rangle, \sigma}} \: (\Tilde{c}^\dagger_{\bm{i}, \sigma} \Tilde{c}_{\bm{j}, \sigma} + \mathrm{H.c.})\\
    + J \sum_{\langle \bm{i}, \bm{j} \rangle} \left( \bm{\hat{S}}_{\bm{i}} \cdot \bm{\hat{S}}_{\bm{j}}
    - \frac{\hat{n}_{\bm{i}} \hat{n}_{\bm{j}}}{4} \right)
    + V \sum_{\langle \bm{i}, \bm{j} \rangle}\hat{n}^\mathrm{h}_{\bm{i}} \hat{n}^\mathrm{h}_{\bm{j}} \ .
\label{eq:t-J}
\end{multline}
We note that, in the $t$-$J$ case, we express the nearest-neighbor interaction $\propto V$ in terms of the hole densities, $\hat{n}^\mathrm{h}_{\bm{i}} = 1 - \hat{n}_{\bm{i}}$, instead of the particle densities $\hat{n}_{\bm{i}}$.
This choice leaves the bulk Hamiltonian unchanged while preventing the dopants from accumulating at the boundaries when $V<0$.

The insights gained from the ground states of $\hat{H}_{t \myphen J}$ and $\hat{H}_{\mathrm{FH}}$ provide a very clear combined picture of the crossover physics, aided by the properties of the respective $t$-$J$ and Fermi-Hubbard Hilbert spaces $\mathcal{H}_{t\myphen J}$ and $\mathcal{H}_\mathrm{FH}$.
In $\mathcal{H}_{t\myphen J}$, doublon-hole fluctuations are disallowed due to the single occupancy constraint.
Thus, the real-space hole correlations provide direct insights into the structure of the dopant pair.
In momentum space, the pairing amplitude $g_{\bm{Q}}(\bm{k})$ provides a basis for a direct comparison between the $t$-$J$ and Hubbard models.
As in the main text, we choose the value $U=8t$ for the on-site repulsion in the Fermi-Hubbard model and set $J = 4 t^2 / U = t/2$ in $\hat{H}_{t \myphen J}$, which serves as the most accurate point of comparison based on the Schrieffer-Wolff transformation connecting the models~\cite{Auerbach1994-InteractingElectronsQuantum}.

\begin{figure*}[t!!]
\centering
\includegraphics[width=\textwidth]{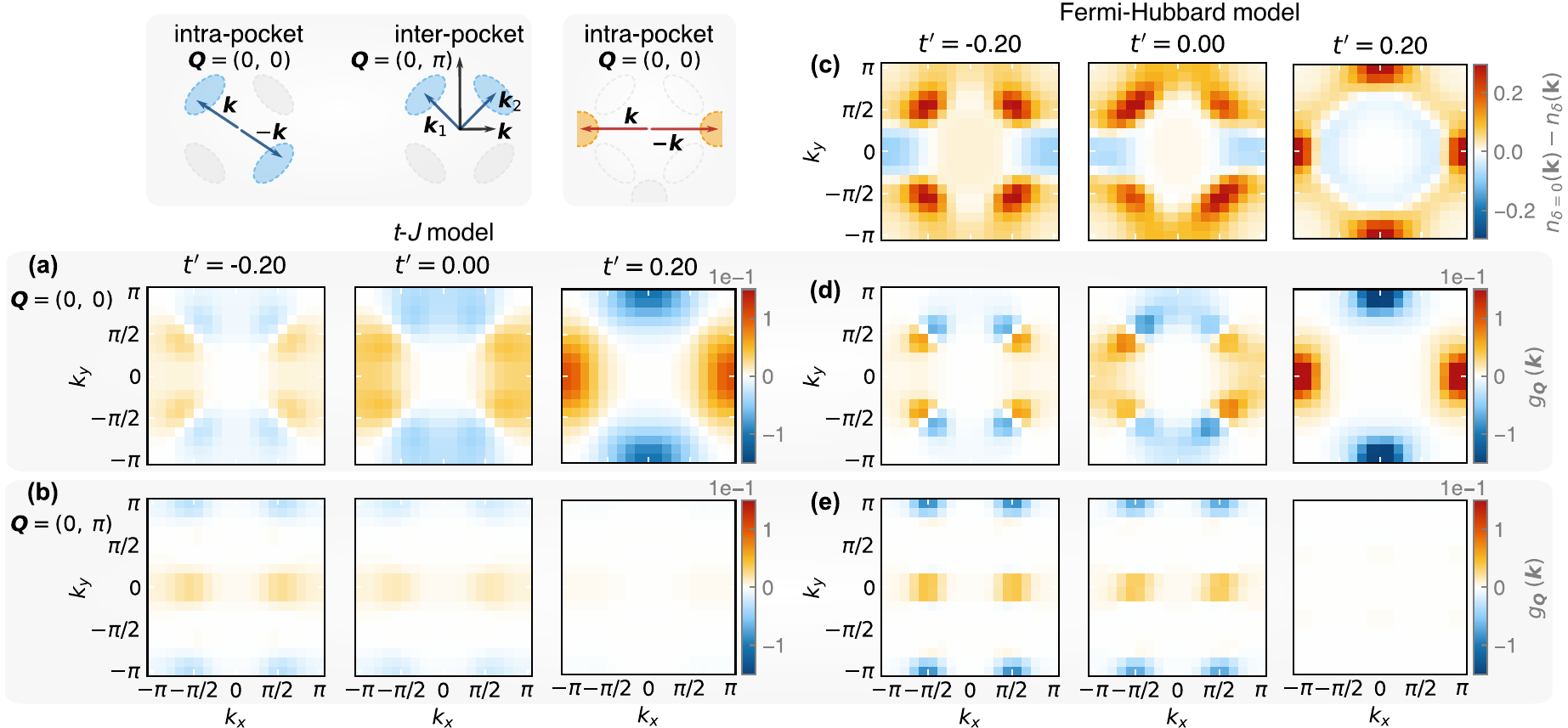}
\caption{
    \textbf{The momentum-space crossover is common to the Fermi-Hubbard and $t$-$J$ models.}~
    (\textbf{a}, \textbf{b}) 
    Momentum-space pair structure in the $t$-$t'$-$J$ model, obtained using DMRG on an $8 \times 8$ lattice with open boundary conditions (OBCs).
    We observe the same qualitative behavior as in the Fermi-Hubbard model (shown in Fig.~\ref{fig_k_space} of the main text and re-printed in (d,e)) indicating the same universal crossover.
    Namely, we find $d$-wave pairing in the $\bm{Q}=(0, 0)$ c.o.m. momentum sector for all considered values of $t'$, corresponding to intra-pocket processes (sketched in the top row).
    On the hole-doped side ($t'=-0.2t$), the pairing amplitude $g_{\bm{Q}}(\bm{k})$ is concentrated around the nodal regions.
    On the electron-doped side ($t'=0.2t$), the weight is concentrated at the anti-nodes.
    As $t'$ decreases, we observe a build-up of weight in the $\bm{Q}=(0, \pi)$ sector, which points towards inter-pocket pairing (top-row sketch).
    (\textbf{c}) In the related Fermi-Hubbard model, the difference of momentum space occupation numbers $n^\mathrm{FH}_\mathrm{0h}(\bm{k}) - n^\mathrm{FH}_\mathrm{2h}(\bm{k})$ shows holes accumulating in the nodal regions (left), while electron dopants occupy the anti-node (right).
    Since $n^\mathrm{FH}_\mathrm{0h}(\bm{k})$ is non-trivial in the Fermi-Hubbard Hilbert space, the difference gives a good indication of the dopant momenta.
    (\textbf{d}, \textbf{e}) Pairing amplitudes in the Fermi-Hubbard model.
    The data are the same as in Fig.~\ref{fig_k_space} of the main text; re-printed for visual comparison.
    We attribute the tendency towards $C_4$-symmetry breaking in the Fermi-Hubbard model, most notable at $t'=0$, to imperfect numerical convergence.
}
\label{supp_fig_fermi_hubbard}
\end{figure*}

In Fig.~\ref{supp_fig_fermi_hubbard}, we compare the pairing amplitude in the two models for a scan of $t'$ at a fixed value $V=0$.
We observe that the pairing amplitude $g_{\bm{Q}}(\bm{k})$ in the $t$-$J$ model (Fig.~\ref{supp_fig_fermi_hubbard}(a,b)) shows the same qualitative behavior as in the Fermi-Hubbard case.
That is, we find both inter-pocket and intra-pocket processes on the hole doped side ($t'=-0.2t$), resulting in shared weight between the $\bm{Q}=(0,0)$ and $\bm{Q} = (0, \pi)$ c.o.m. momentum sectors.
On the electron-doped side ($t'=0.2t$), inter-pocket processes are absent, resulting in zero c.o.m. momentum pairing.

Information about the dopant momenta is directly available in the Fermi-Hubbard Hilbert space, where the momentum space occupation number at half-filling $n^\mathrm{FH}_\mathrm{0h}(\bm{k})$ is non-trivial.
The difference $n^\mathrm{FH}_\mathrm{0h}(\bm{k}) - n^\mathrm{FH}_\mathrm{2h}(\bm{k})$, displayed in Fig.~\ref{supp_fig_fermi_hubbard}(c), confirms our picture of hole dopants accumulating around the nodal regions, whereas electron dopants occupy the anti-nodes.

For direct comparison, Fig.~\ref{supp_fig_fermi_hubbard}(d,e) shows $g_{\bm{Q}}(\bm{k})$ in the Fermi-Hubbard model, the same as in Fig.~\ref{fig_k_space} of the main text.
The closely matching results between both models provide strong evidence that they share the same pairing crossover.
Moreover, we note that the shift in weight of $g_{\bm{Q}}(\bm{k})$ from the node to the anti-node precisely follows the momentum-space occupation number $n(\bm{k})$.
\\
\begin{figure}[t!!]
\centering
\includegraphics[width=\linewidth]{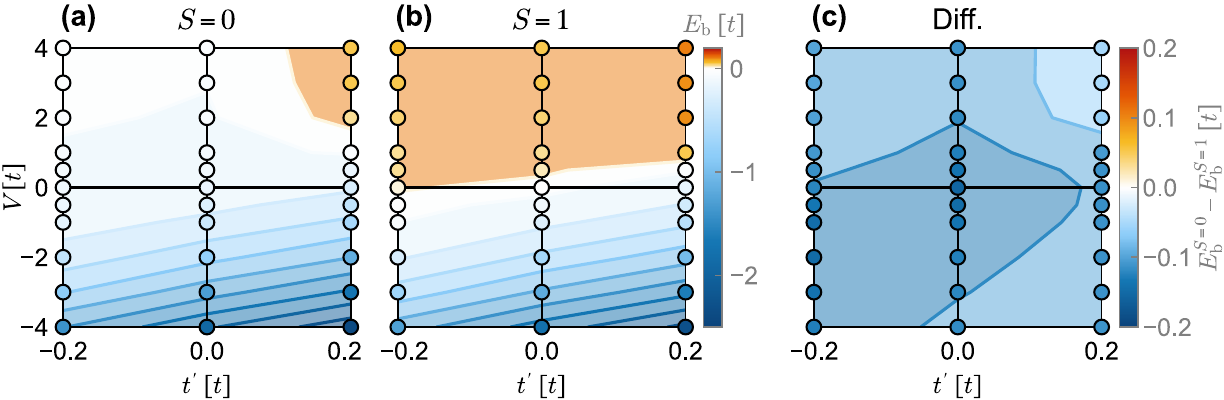}
\caption{
    \textbf{Pair binding energies $\bm{E_\mathrm{b}}$ in the total spin $\bm{S=0}$ and $\bm{S=1}$ sectors.}~
    The energies are calculated from the $0$-, $1$-, and $2$-hole DMRG ground states in the $8\times8$ $t$-$t'$-$J$-$V$ model with OBCs.
    Negative values indicate the formation of a bound pair of the two dopants.
    The data-points represent the same calculations as used in Fig.~\ref{fig_crossover}(c) of the main text, the contours are obtained by linear interpolation and serve as guides to the eye.
    (\textbf{a}) In the $S=0$ sector, the binding energy is negative at all parameters, except for the combination of electron doping ($t'=0.2t$) and strong repulsive interactions ($V\geq2t$).
    The interpolated $E_\mathrm{b} > 0$ area is indicated by gray shading in Fig.~\ref{fig_crossover}(a).
    The binding energies of the extended pair on the repulsive and on the hole-doped side are on the order $E_\mathrm{b}^{d=3} \approx -0.1 \: t$ and depend only weakly on $V$ and $t'$.
    As one would expect from the large weight on nearest-neighboring sites, the tightly bound pair can be significantly more strongly bound, especially for the case with attractive $V$.
    (\textbf{b}) In the total spin $S=1$ sector, the dependence on $V$ and $t'$ is similar but binding is weaker ($E_\mathrm{b}^{S=0} < E_\mathrm{b}^{S=1}$).
    The binding energy becomes positive on the repulsive side, so we do not expect a bound extended pair configuration.
    (\textbf{c}) The difference in energy between the $S=1$ and $S=0$ ground states with two dopants confirms that the $S=0$ sector is lower in energy across the whole parameter range, suggesting that singlet pairing is favored.
}
\label{supp_fig_energies}
\end{figure}
\begin{figure}[t!!]
\centering
\includegraphics[width=\linewidth]{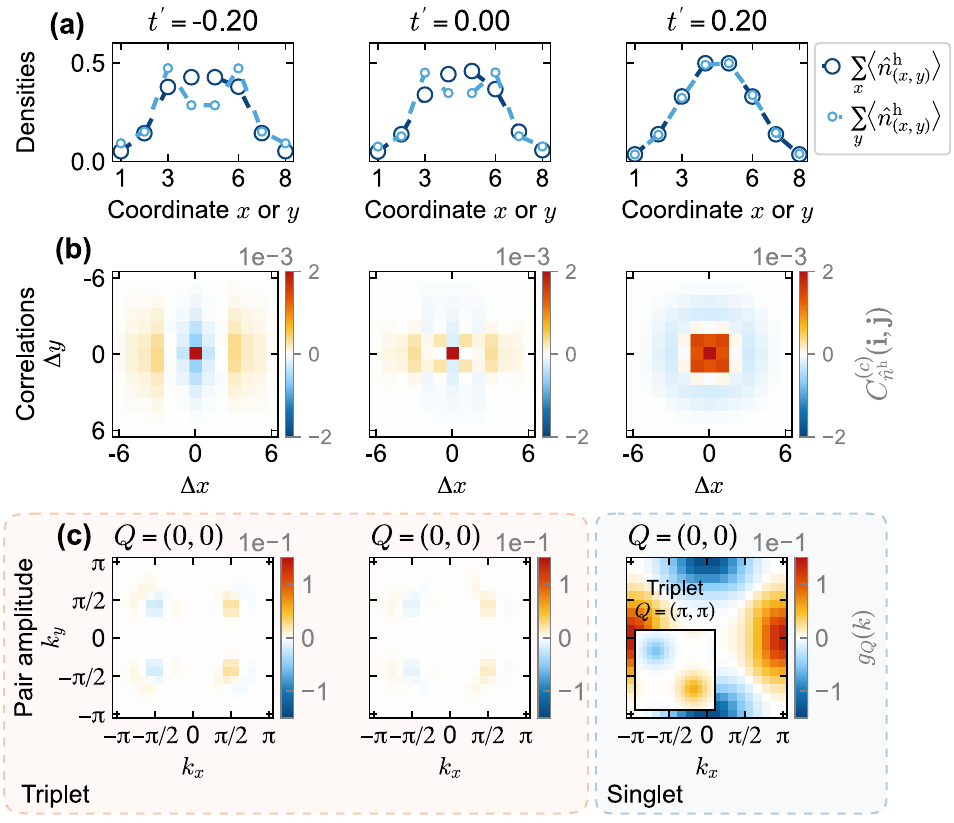}
\caption{
    \textbf{Absence of a competing triplet pairing instability.}~
    Ground states in the total spin $S=1$ sector of the $t$-$t'$-$J$ model on an $8 \times 8$ lattice with OBCs.
    (\textbf{a}) Comparing the dopant densities summed along either the $x$ or $y$ direction reveals a $C_4$ symmetric charge configuration on the electron doped side ($t'=0.2t$), whereas the $C_4$ symmetry is broken for the other considered values of $t'$.
    (\textbf{b}) The density correlations on the hole-doped side (left), show anticorrelation along $y$ and positive correlations at $|\Delta x| \geq 3$, suggesting the formation of separate high-density regions containing one dopant each.
    This unbound configuration is qualitatively different from the extended pair encountered at $S = 0$.
    Meanwhile, the tightly-bound configuration on the electron-doped side is nearly indistinguishable from the $S=0$ case (see Fig.~\ref{supp_fig_real_space}(b) for reference).
    (\textbf{c}) Pairing amplitudes $g_{\bm{Q}}(\bm{k})$ evaluated from the overlaps $\langle \mathrm{0h} \ S=1 | \hat{\Delta}_{\bm{ij}}^{\dagger(\mathrm{s})}| \mathrm{2h} \ S=1 \rangle$ (singlet) and $\langle \mathrm{0h} \ S=0 |\hat{\Delta}_{\bm{ij}}^{\dagger(\mathrm{t})}| \mathrm{2h} \ S=1 \rangle$ (triplet).
    At $t' \leq 0.0$ and c.o.m. momentum $\bm{Q}= \bm{0}$ we find only weak triplet pairing and near-zero singlet pairing (singlet not shown), consistent with unbound dopants.
    On the electron-doped side, strong $\bm{Q} = \bm{0}$ singlet pairing confirms that the tightly bound pair is the same as in the $S=0$ sector.
    Triplet pairing is near zero at $\bm{Q} = \bm{0}$ (not shown), but we observe the $\bm{Q} = (\pi, \: \pi)$ $p$-wave triplet component identified by Ref.~\cite{Jiang2021-GroundstatePhaseDiagram} (inset).
}
\label{supp_fig_triplet}
\end{figure}
\section{Absence of Competing Triplet Pairing}
\label{suppsec:Triplet}
Besides the total spin $S= 0$ ground states analyzed in the main part of our work, we perform a thorough scan of the $S = 1$ sector.
Thereby, we confirm that there are no competing ground-state pair configurations outside the crossover we establish.
For all considered values of $t'$ and $V$, we calculate the $S=1$ ground state with two dopants in the $8 \times 8$ $t$-$t'$-$J$-$V$ system with OBCs.
We extract the binding energy
\begin{equation}
    E_\mathrm{b}^{(S)} = (E_\mathrm{2h}^{(S)} - E_\mathrm{0h}^{(S=0)}) - 2(E_\mathrm{1h}^{(S=1/2)} - E_\mathrm{0h}^{(S=0)})
\end{equation}
and compare the $S=0$ and $S=1$ cases in Fig.~\ref{supp_fig_energies}.
The comparison provides several key insights.

First, as discussed in the main text, the $S=0$ binding energies are negative for most considered parameter-combinations, indicating bound pairs on both sides of the crossover.

For the $S=1$ case, there is a similar strong attraction on the tightly-bound side of the crossover.
However, the binding energies become positive for repulsive interactions and towards the hole-doped side, suggesting the absence of a bound extended-pair configuration.
The energy of the $S=1$ ground state is always higher than in the $S=0$ case, suggesting that singlet pairing is preferred.
As displayed in Fig.~\ref{supp_fig_energies}(c), the energy difference between the $S=1$ and $S=0$ ground states varies little over most of the parameter range, and its magnitude is roughly consistent with the finite-size cost of the spin excitation $E_\mathrm{0h}^{(S=1)} - E_\mathrm{0h}^{(S=0)} = 0.10 \: t$.

Thus, we form the following qualitative picture of the $S=1$ ground state.
On the tightly-bound side of the crossover, we expect to find the same $\mathrm{(cc)}$-type singlet pair, accompanied by a separate spin excitation in the AFM background.
On the extended-pair side, the spin excitation  presumably suffices to break up the pair into individual (same-spin) polarons.

In Fig.~\ref{supp_fig_triplet}, we confirm this picture by going beyond the binding energy.
The figure shows the real-space densities, density correlations, and $k$-space pairing amplitudes $g_{\bm{Q}}(\bm{k})$ for the $S=1$ ground states.
On the hole-doped side ($t'=-0.2 t$), the dopant density breaks the $C_4$ symmetry and separates into two high-density regions in the left and right half of the system (Fig.~\ref{supp_fig_triplet}(a)).
The real-space correlations confirm a strong tendency for exactly one dopant to occupy each half of the lattice, confirming the unbound state of the dopants indicated by the binding energies (Fig.~\ref{supp_fig_triplet}(b)).
This behavior is in stark contrast to the bound extended pair configuration encountered in the $S=0$ sector.
On the electron-doped side, the density correlations reveal a tightly bound configuration that is nearly indistinguishable from the $S = 0$ case (shown in Fig.~\ref{supp_fig_real_space}), suggesting that the pairing mechanism in this regime remains unchanged.
We confirm this by computing the additional overlaps
\begin{align}
    \langle \mathrm{0h} \ S=1 | \hat{\Delta}_{\bm{ij}}^{\dagger (\mathrm{s})} | \mathrm{2h} \ S = 1 \rangle \ , \\
    \text{and} \quad \langle \mathrm{0h} \ S=0 | \hat{\Delta}_{\bm{ij}}^{\dagger (\mathrm{t})} | \mathrm{2h} \ S = 1 \rangle \ ,
\end{align}
based on additional half-filling ground states in the $S=1$ sector and the singlet or triplet pair creation operators.
We find that the pairing amplitude $g_{\bm{Q}}(\bm{k})$ only has significant weight in the singlet sector for $t' = 0.2  t$ and $\bm{Q} = \bm{0}$ (Fig.~\ref{supp_fig_triplet}(c)).
The additional pairing expectation values also corroborate the unbinding toward the hole-doped side, where we find only weak triplet pairing at $\bm{Q} = \bm{0}$.

Taken together, we find no evidence for a competing triplet pairing instability, which is an important result in light of recent reports of $p$-wave pairing in related models~\cite{Cao2025-PairingPhaseDiagram, Karlsson2026-CooperCondensationPairb}.
We observe unbound dopants in the $S=1$ sector on the hole-doped side.
On the electron-doped side, strong singlet $(\mathrm{cc})$ pairing survives the introduction of the background spin excitation.
This is the only case where we observe appreciable weight also in the triplet pairing sector in the shape of a $\bm{Q} = (\pi, \: \pi)$ $p$-wave component.
However, this component has been established as a secondary ordering derived from $d$-wave pairing and $(\pi, \: \pi)$ AFM order~\cite{Psaltakis1983-SuperconductivitySpindensityWaves, Jiang2021-GroundstatePhaseDiagram}.
\begin{figure}[t!!]
\centering
\includegraphics[width=\linewidth]{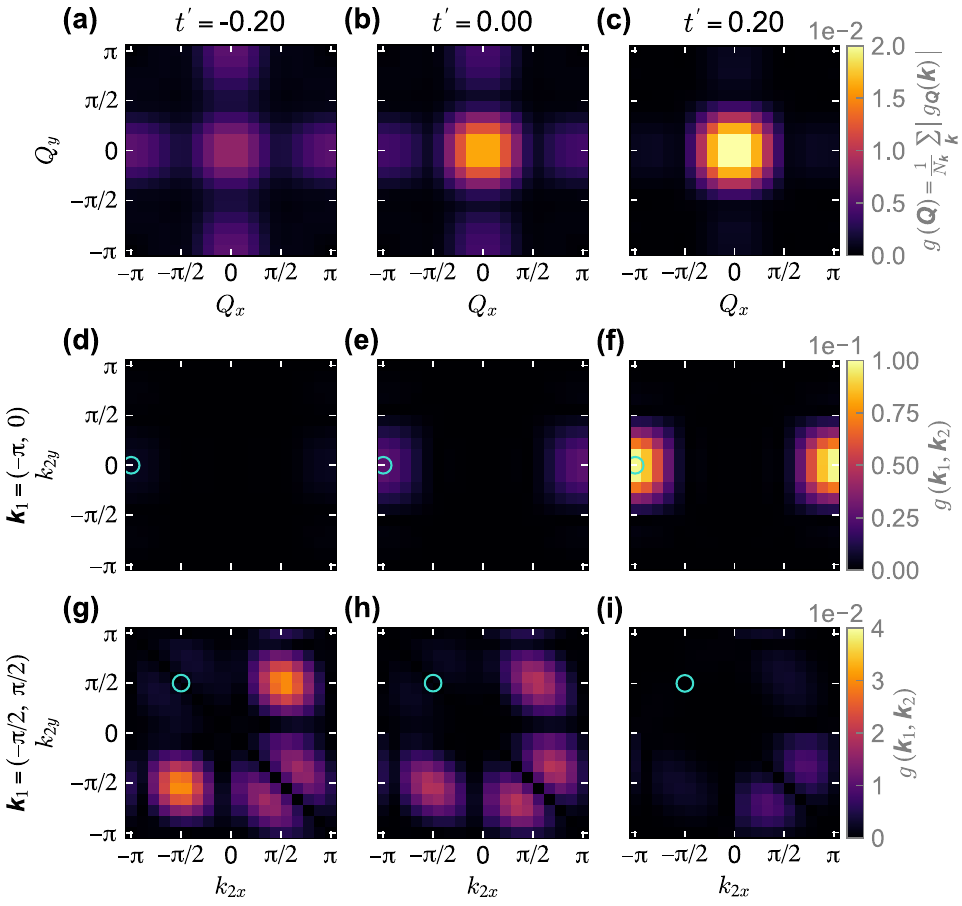}
\caption{
    \textbf{Complementary perspective on the momentum-space pairing structure.}~
    Magnitudes of the pairing amplitude in terms of the c.o.m. momentum ($g(\bm{Q})$, top), or in terms of the single-particle momenta $\bm{k}_1$ and $\bm{k}_2$ ($|g(\bm{k}_1, \bm{k}_2)|$, bottom) for different values of $t'$.
    (\textbf{a-c}) By summing over the relative momentum $\bm{k}$, we confirm that meaningful weight is found only for $\bm{Q}$ near the $(0,\: 0)$ and $(0, \: \pi)$ points.
    We find weights in both of these sectors on the hole-doped side ($t' = -0.2  t$), while the electron-doped side features only $\bm{Q} = (0, \: 0)$ pairing.
    (\textbf{d-f}) For $\bm{k}_1 = (-\pi, \: 0)$ at the anti-node, pairing is found only for positive $t' \gtrsim 0$ and for intra-pocket processes, i.e., $\bm{k}_2 \approx -\bm{k}_1$.
    The weight of inter-pocket processes ($\bm{k}_2 \approx (0, \: \pm \pi)$) is near zero.
    (\textbf{g-i}) For $t' = -0.2  t$ and $\bm{k}_1 = (-\pi/2, \: \pi/2)$ at the nodal point, there are significant contributions from both intra-pocket pairing $\bm{k}_2 \approx -\bm{k}_1$ and inter-pocket pairing $\bm{k}_2 = \pm (\pi/2, \pi/2)$ (left).
    With increasing $t'$, the overall weight decreases while the relative weight of the contributions shifts towards intra-pocket pairing.
}
\label{supp_fig_k_space}
\end{figure}
\section{Momentum-Space Pair Structure}
\label{suppsec:g_k_k_prime}
Complementary to the main text, different aspects of the pairing amplitude $g$ are analyzed in Fig.~\ref{supp_fig_k_space}.
First, we explicitly confirm that meaningful weight is found only near the c.o.m. momentum $\bm{Q} = (0, \: 0)$ and $\bm{Q} = (0, \: \pi)$ points, by considering the amplitude
\begin{align}
    g(\bm{Q}) = \frac{1}{N_{\bm{k}}} \sum_{\bm{k}} |g_{\bm{Q}}(\bm{k})| ,
\end{align}
where $N_{\bm{k}}$ is the number of summands in the relative-momentum $\bm{k}$ sum.
In Figs.~\ref{supp_fig_k_space}(a-c), we again observe the shift from only $\bm{Q}=(0, \: 0)$ pairing on the electron-doped side ($t' = 0.2  t$) towards a superposition of both the $\bm{Q}=(0, \: 0)$ and $\bm{Q}=(0, \: \pi)$ sectors on the hole-doped side ($t' = -0.2  t$).

As an alternative to the c.o.m. and relative momenta, one may define
\begin{equation}
    g(\bm{k}_1, \bm{k}_2) = \sum_{\bm{ij}} e^{i \bm{k}_1 \cdot \bm{i}} e^{i \bm{k}_2 \cdot \bm{j}} \langle \mathrm{0h} | \hat{\Delta}^{\dagger(s)}_{\bm{ij}} | \mathrm{2h} \rangle \
\end{equation}
in terms of the single-particle momenta $\bm{k}_1$ and $\bm{k}_2$.
While the nodal structure of $g_{\bm{Q}}(\bm{k})$ gives direct access to the pairing symmetry at the $C_4$-invariant momenta $\bm{Q} = \bm{0}$ and $\bm{Q} = (\pi, \: \pi)$, $g(\bm{k}_1, \bm{k}_2)$ allows one to read off the involved processes more directly.

In Figs.~\ref{supp_fig_k_space}(d-i), we show the magnitude of the pairing amplitudes $|g(\bm{k}_1, \bm{k}_2)|$, comparing different values $t'$; and $\bm{k}_1$ near either the node or the anti-node.
By relating $\bm{Q} = \bm{k}_1 + \bm{k}_2$ and $\bm{k} = \frac{1}{2} (\bm{k}_1 - \bm{k}_2)$ to the single-particle momenta, we confirm the following picture of pairing:
The $\bm{Q} = \bm{0}$ signal in Fig.~\ref{fig_k_space}(b) can be associated with intra-pocket pairing $\bm{k}_1 = -\bm{k}_2$. On the hole-doped side ($t'=-0.2t$), the weight comes mainly from the nodal regions at $\bm{k}_1 = (\pi/2, \: \pi/2)$ (Fig.~\ref{supp_fig_k_space}(d, g)), on the electron-doped side ($t'=0.2t$) it comes from the anti-node at $\bm{k}_1 = (0, \: \pi)$ (Fig.~\ref{supp_fig_k_space}(f, i)).
Additionally, for $\bm{k}_1 = (-\pi/2, \pi/2)$ in one of the hole pockets, we observe significant weight in the other pocket $\bm{k}_2 = \pm (\pi/2, \: \pi/2)$ for $t' \lesssim 0$.
These inter-pocket processes can account for the $\bm{Q} = (0, \: \pi)$, $\bm{k} = (\pi/2, \: 0 \: \text{or} \: \pi)$ contribution reported on the hole-doped side in Fig.~\ref{fig_k_space}(c) of the main text.
This process is nearly completely absent on the electron-doped side, in agreement with the truncated-basis calculation in the $\mathrm{(cc)}$ channel.
\begin{figure}[t!!]
\centering
\includegraphics[width=\linewidth]{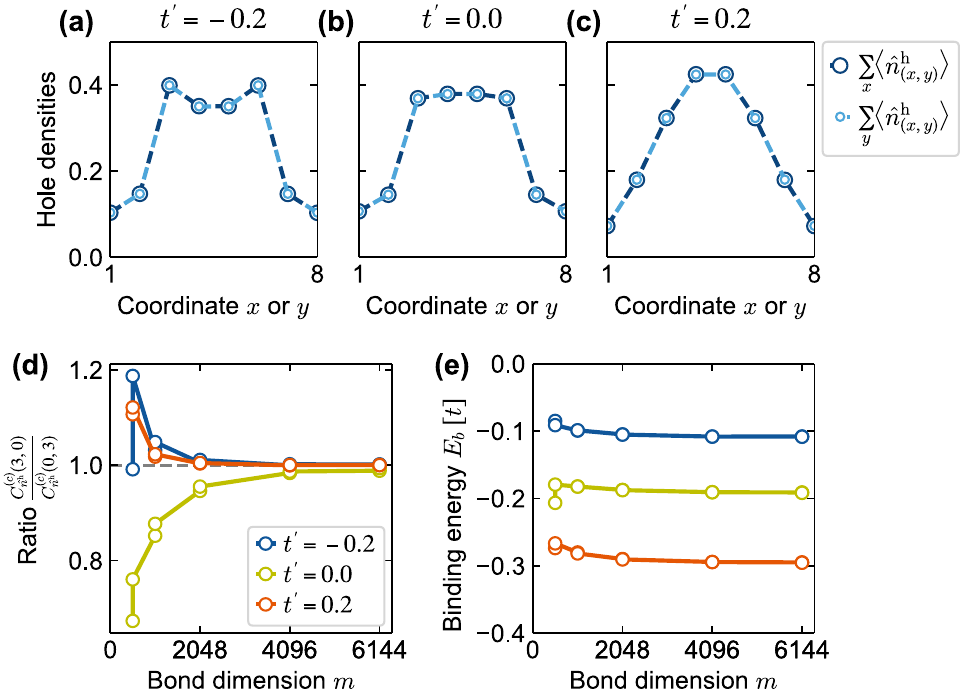}
\caption{
    \textbf{DMRG convergence.}~
    Monitoring the binding energy and the $C_4$ symmetry of observables for the $8 \times 8$ $t$-$t'$-$J$ system.
    (\textbf{a-c}) Hole densities $\langle \hat{n}^\mathrm{h}_{(x, y)} \rangle$ summed over one of the dimensions $x$ or $y$ and plotted against the other.
    No significant breaking of the underlying lattice symmetry is observed.
    (\textbf{d}) The ratio $C^{(c)}_{\hat{n}^\mathrm{h}}(\bm{d}=(3, 0)) / C^{(c)}_{\hat{n}^\mathrm{h}}(\bm{d}=(0, 3))$ quantifies the $C_4$ symmetry breaking for the density correlations used to identify the extended pair configuration in Fig.~\ref{fig_real_space_scan_size} of the main text.
    (\textbf{e}) The binding energy $E_\mathrm{b}$ is well converged at $m = 6\:144$, indicating bound pair configurations for all considered values of $t'$.
}
\label{supp_fig_convergence}
\end{figure}
\section{DMRG}
\label{suppsec:DMRG}
We use DMRG in the framework of matrix product states (MPS)~\cite{Schollwoeck2011-DensitymatrixRenormalizationGroup} implemented in the SyTeN toolkit~\cite{hubig:_syten_toolk}.
Throughout this work, we use DMRG to study square systems with $L_x = L_y$ and open boundary conditions.
In contrast to the $L_y<L_x$ cylinder geometry commonly used in DMRG studies, this geometry preserves the underlying $C_4$ symmetry of the lattice.
We exploit the full $\mathrm{U}(1) \times \mathrm{SU}(2)$ symmetry of the particle number and spin rotation, working with a fixed particle number $N$ and total spin $S$.
We use a mixture of the single-site and two-site DMRG algorithms, starting from a Fermi-sea initial state.
In early stages of our calculations, global subspace expansion is used to increase the bond dimension, as proposed for use in time evolution in Ref.~\cite{Yang2020-TimeDependentVariational}.

Since the one-dimensional MPS representation of the ground state breaks the $C_4$ symmetry, monitoring the symmetry of observables is a valuable indicator of convergence.
For the $8 \times 8$ $t$-$t'$-$J$ system, commonly used throughout our work, Fig.~\ref{supp_fig_convergence}(a-c) compares the hole densities in the ground states, summed over either the $x$ or $y$ direction.
The curves coincide and are mirror-symmetric, indicating the $C_4$ symmetry of the hole distribution.
Fig.~\ref{supp_fig_convergence}(d, e) tracks the convergence of the binding energy $E_\mathrm{b}$ and the ratio of correlations $C^{(c)}_{\hat{n}^\mathrm{h}}(\bm{d}=(3, 0)) / C^{(c)}_{\hat{n}^\mathrm{h}}(\bm{d}=(0, 3))$ with the bond dimension $m$.
Since the binding energy is a small difference $|E_\mathrm{b} |\ll |E_{0/1/2 \mathrm{h}}|$, the convergence of this quantity is important to verify.
As shown in Fig.~\ref{supp_fig_convergence}(e), we confirm bound pairs $E_\mathrm{b} < 0$ at all considered values of $t'$.
Finally, we quantify the $C_4$ symmetry breaking of the density correlation function.
For the $8 \times 8$ system, deviations from $1$ are below $1 \%$ at $m = 6\:144$.
For the largest $10 \times 10$ lattices, presented in Fig.~\ref{fig_real_space_scan_size} of the main text, deviations are between $3 \%$ and $15 \%$ using $m = 8\:192$ for the different considered values of $t'$, marking the limit of computational capabilities.
\begin{figure}[t!!]
\centering
\includegraphics[width=\linewidth]{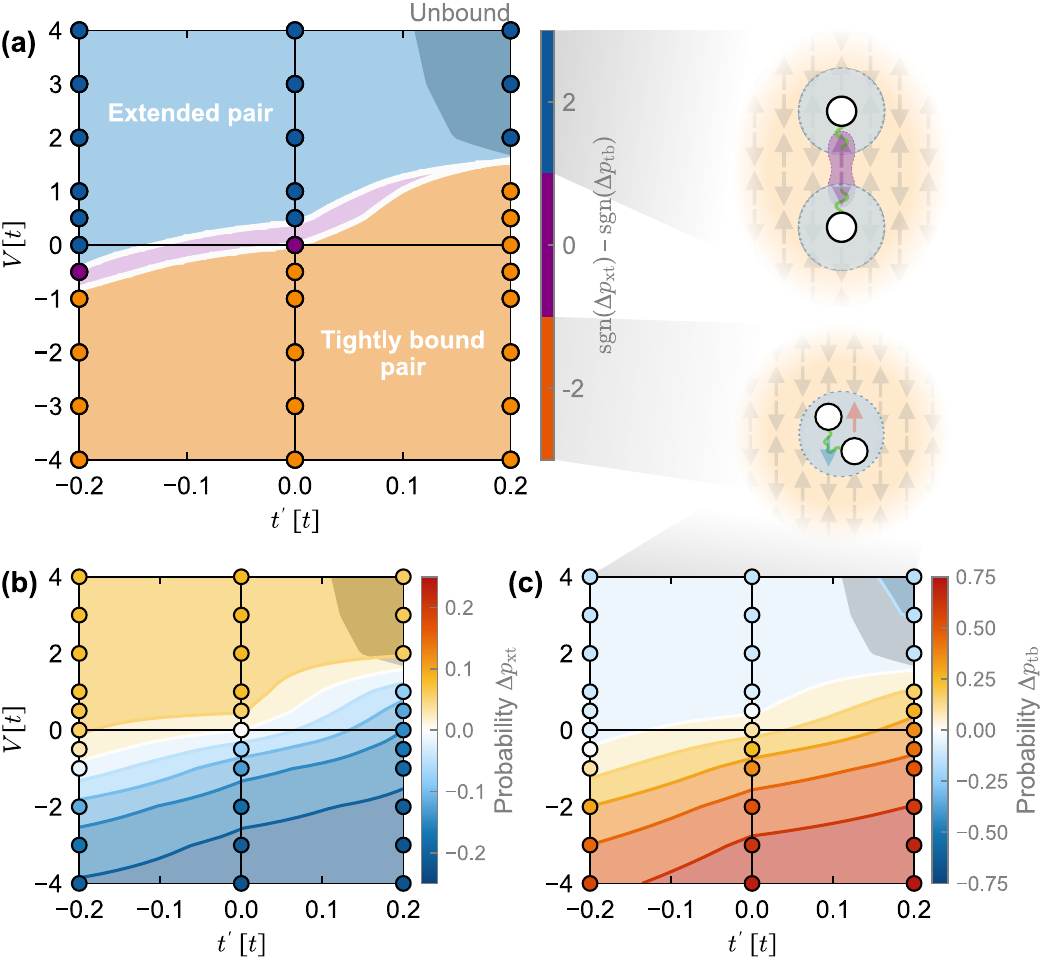}
\caption{
\textbf{Capturing the pairing diagram through characteristic pair configurations.}~
    (\textbf{a}) Crossover from extended to tightly bound paring in the $8\times8$ $t$-$t'$-$J$-$V$ model, identified via the distance-$3$ versus (next-)nearest-neighbor dopant configurations, sketched on the right.
    The values $\Delta p_\mathrm{conf}$ compare the probability of observing a given charge configuration to the expectation from the unconnected density distribution.
    In close agreement with Fig.~\ref{fig_crossover}(a) of the main text, focusing on the two characteristic configurations suggests extended pair formation ($\Delta p_\mathrm{xt}>0$, $\Delta p_\mathrm{tb}<0$) on the hole-doped ($t'=-0.2t$) and the repulsive ($V>0$) side and the formation of tightly bound pairs of dopants ($\Delta p_\mathrm{tb}>0$, $\Delta p_\mathrm{xt}<0$) on the electron-doped ($t'=0.2t$) and the attractive ($V<0$) side.
    Close to the expected crossover line at $V - 4t' \approx 0$, we identify a narrow mixed-pairing regime via ($\Delta p_\mathrm{xt}>0$, $\Delta p_\mathrm{tb}>0$).
    The transitions between the pairing regimes are defined by linear interpolation of the $\Delta p_\mathrm{conf} = 0$ lines in the pairing diagram.
    The colored points indicate the signs of $\Delta p_\mathrm{conf}$ for the individual DMRG ground-state calculations.
    (\textbf{b}, \textbf{c}) Values of $\Delta p_\mathrm{xt}$ (b) and $\Delta p_\mathrm{tb}$ (c) that combine to define the diagram shown in (a).
    The contour lines are obtained by linear interpolation and serve as a guide to the eye.
    Their slopes qualitatively reflect the combined tuning parameter $V - 4t'$.
    The gray-shaded areas in the top right indicate unbound dopants ($E_\mathrm{b}>0$), identified by linear interpolation of the binding energies presented in Fig.~\ref{supp_fig_energies}.
}
\label{supp_fig_V_t_prime_diagram}
\end{figure}
\section{Characteristic Pair Configurations}
We perform a quantitative investigation of the charge correlations to provide direct evidence that the crossover from extended to tightly bound pairing can be characterized through two distinct dopant configurations.
Motivated by the density correlation function shown in Fig.~\ref{fig_real_space_scan_size}, we propose the distance-$3$ configuration, defined by $|\Delta x| < |\Delta y| = 3$ or $|\Delta y| < |\Delta x| = 3$, to be characteristic of the extended pair.
In contrast, tightly-bound pairing is associated with dopants residing on nearest or next-nearest neighbor sites.

We demonstrate that limiting our analysis to only these two configurations suffices to reveal the pairing diagram sketched in Fig.~\ref{fig_crossover}(a) of the main text, while offering an avenue to quantify the crossover in the charge sector.
To this end, we consider the probability of finding a pair in either reference configuration (${\rm conf}={\rm tb}, {\rm xt}$), defined as
\begin{equation}
    p_\mathrm{conf} = \frac{\sum_{(\bm{i}, \bm{j}) \in \mathrm{conf}} \langle \hat{n}^h_{\bm{i}} \hat{n}^h_{\bm{j}} \rangle}{\sum_{\bm{i} \neq \bm{j}} \langle \hat{n}^h_{\bm{i}} \hat{n}^h_{\bm{j}} \rangle} \ .
\end{equation}
By comparing the probabilities $p_\mathrm{conf}$ for either pair configuration to the expectations from the unconnected density distribution
\begin{equation}
    p_\mathrm{conf}^\mathrm{(uncorr)} = \frac{\sum_{(\bm{i}, \bm{j}) \in \mathrm{conf}} \langle \hat{n}^h_{\bm{i}} \rangle \langle \hat{n}^h_{\bm{j}} \rangle}{\sum_{\bm{i} \neq \bm{j}} \langle \hat{n}^h_{\bm{i}} \rangle \langle \hat{n}^h_{\bm{j}} \rangle} \ ,
\end{equation}
we define the tendency to form a given type of pair through positive values of the difference $\Delta p_\mathrm{conf} = p_\mathrm{conf} - p_\mathrm{conf}^\mathrm{(uncorr)}$.

Based on this criterion, Fig.~\ref{supp_fig_V_t_prime_diagram}(a) defines a pairing diagram that captures the crossover from extended to tightly bound pairing, solely in terms of the two characteristic configurations.
Specifically, we identify a regime of extended-pair formation ($\Delta p_\mathrm{xt}>0$, $\Delta p_\mathrm{tb}<0$), separated from tightly bound pairing ($\Delta p_\mathrm{tb}>0$, $\Delta p_\mathrm{xt}<0$) by a narrow band in parameter space near the $V - 4t' = 0$ line that is characterized by mixed pairing ($\Delta p_\mathrm{xt}>0$, $\Delta p_\mathrm{tb}>0$).

The values $\Delta p_\mathrm{xt}$ and $\Delta p_\mathrm{tb}$, from which the diagram is obtained, are shown in Fig.~\ref{supp_fig_V_t_prime_diagram}(b,c).
In addition to extracting qualitative information about the pairing crossover, large probabilities $p_\mathrm{tb} \geq \Delta p_\mathrm{tb} \geq 1/3$ observed on the tightly-bound pair side of the crossover imply that, in the $t$-$J$ Hilbert space, pairing can be identified through small number of snapshot-type projective measurements of the dopant distribution that are available to quantum simulation experiments.
Thus, in the low-doping limit, we expect a strong signal of the pairing crossover in the charge sector alone.
At elevated doping, the pairing characteristics may then be experimentally evaluated by the combined spin-charge correlations discussed in the main text and Sec.~\ref{suppsec:finite_doping}.

\begin{figure}[t!!]
\centering
\includegraphics[width=\linewidth]{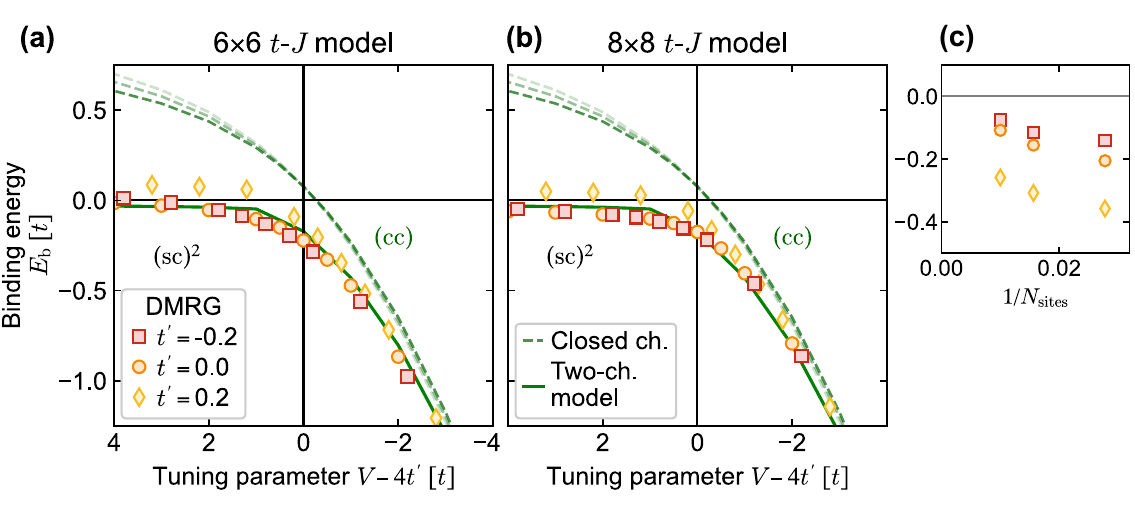}
\caption{
\textbf{Finite-size comparison of the binding energy.}~
    Comparing the pair binding energy $E_\mathrm{b}$ for different system sizes $6\times6$ (\textbf{a}) and $8\times8$ (\textbf{b}) used in the DMRG calculation to predictions from the effective model.
    The energy of the $(\mathrm{cc})$ channel $E^{(\mathrm{cc})}$ (dashed green) is presented for different maximum string lengths $l_\mathrm{max} \in \{6, 8, 10\}$ (light to dark lines).
    The same truncated basis data, obtained at $t'=0$, is shown in (a) and (b).
    On the tightly-bound side of the crossover, the $(\mathrm{cc})$ prediction is robust to different choices of the maximum string length, while a dependence on $l_\mathrm{max}$ persists for the case of strong repulsive interactions.
    For both considered system sizes, the DMRG results are in remarkable agreement with the two-channel prediction (solid green line), obtained via the closed-channel results at $l_\mathrm{max} = 10$.
    The trend with increasing system size suggests that $|E_\mathrm{b}|$ is slightly overestimated on the tightly-bound side and slightly underestimated on the extended-pair side.
    Close to resonance ($V - 4t' \sim 0$), the finite-size shifts are minimal.
    A direct comparison of the results obtained in systems of up to $10\times 10$ sites (\textbf{c}) at $V=0$, consistently features $E_\mathrm{b} < 0$.
}
\label{supp_fig_size_comparison}
\end{figure}
\section{Finite-Size Comparison}
In the following, we perform a detailed investigation of finite-size effects in our calculations of the binding energy.
In Fig.~\ref{supp_fig_size_comparison}(a, b), we compare the DMRG results obtained in the $8\times8$ system, presented in Fig.~\ref{fig_crossover}(c), to calculations in a smaller $6\times6$ lattice, also with OBCs.
In this smaller system, we observe the same qualitative behavior, including the collapse of $E_\mathrm{b}$ as a function of the combined tuning parameter $V-4t'$.
A quantitative comparison indicates a tendency to overestimate the binding energy $|E_\mathrm{b}|$ on the tightly-bound pair side of the crossover, and to underestimate it on the extended-pair side.
The finite-size effects are weak close to the crossover at $V - 4t' \approx 0$, pointing towards a robust resonance scenario.

For the truncated-basis calculations serving as a phenomenological reference to the DMRG results, we assess the impacts of the maximum string length $l_\mathrm{max}$ on the energy of the chargon-chargon closed channel $E^{\mathrm{(cc)}}$ at $t'=0$.
Since $E^{\mathrm{(cc)}}(V=0)$ is fixed to the value obtained in Ref.~\cite{Bermes2026-TwochannelPhysicsLightly}, there is no dependence on $l_\mathrm{max}$ at the $V=0$ point by construction.
On the tightly-bound side of the crossover at $V<0$, the finite-size effects are weak, which is expected from the short confining strings associated with small pairs.
Significant finite-size effects persist only far on the extended-pair side of the crossover, where the expected string length increases.

Finally, a direct comparison between the binding energies obtained using DMRG in systems of up to $10\times10$ sites is displayed in Fig.~\ref{supp_fig_size_comparison}(c).
The comparison is performed at fixed interactions $V=0$ across the different considered values of $t'$.
In all cases, negative values of $E_\mathrm{b}$ indicate the formation of bound pairs.
An unambiguous extrapolation to $N_\mathrm{sites} = L_x \cdot L_y \rightarrow \infty$ is not feasible due to the low number of available system sizes $L_x=L_y$.

\begin{figure}[t!!]
\centering
\includegraphics[width=\linewidth]{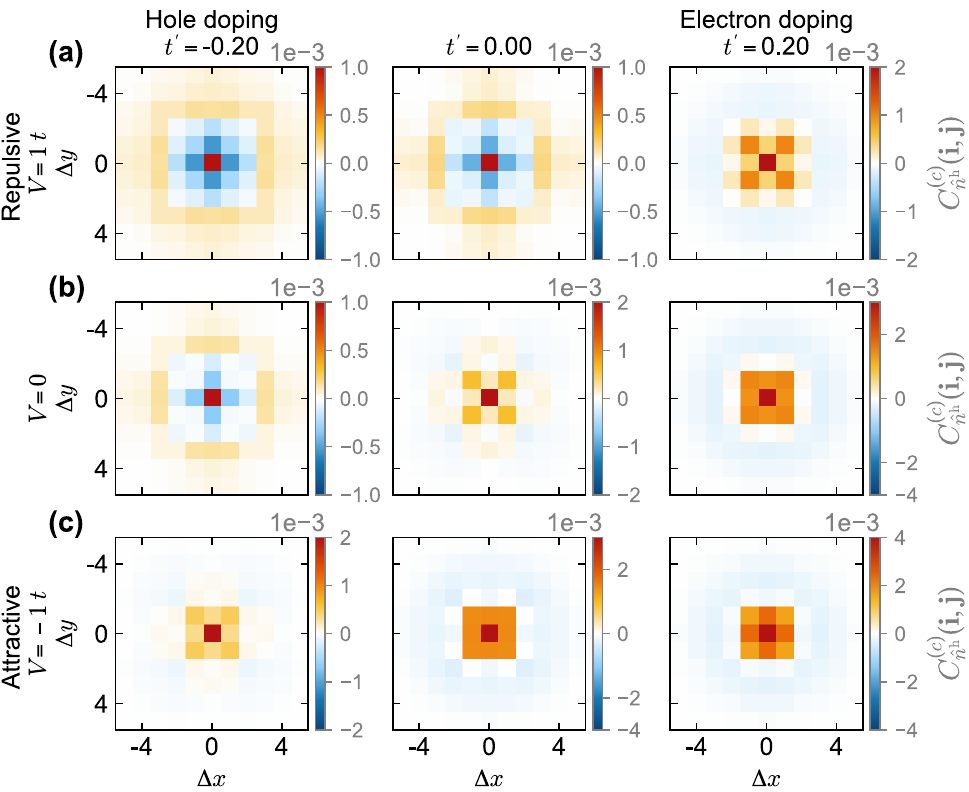}
\caption{
    \textbf{Universal tuning parameter $\bm{V-4t'}$.}~
    The crossover we identify in Fig.~\ref{fig_crossover} of the main text is approximately tuned by the combined parameter $V - 4  t'$.
    (\textbf{a-c}) Comparing the real-space pair structure across $V \in [-t, \: 0, \: t]$ (rows) and $t \in [-0.2t, \: 0, \: 0.2t]$ (columns).
    As we discuss in the main manuscript, we observe extended pairs on the hole-doped ($t' < 0$) and on the repulsive ($V>0$) side (left and center panels in (a); left panel in (b)).
    Spatially tightly bound pairs are found on the electron-doped ($t'>0$) and on the attractive ($V<0$) side (right panel in (b); center and right panels in (c)), while the intermediate configurations are close to the crossover (bottom left to top right diagonal).
    The extremely similar structures along the upward diagonals (where $V - 5  t'$ is constant) are in agreement with the suggested combined tuning parameter $V - 4t'$.
    Thus, the similar effects of $t'$ and $V$ on the pair structure extend beyond the pair size to the site-resolved real-space correlation patterns.
}
\label{supp_fig_real_space}
\end{figure}
\section{Universal Tuning Parameter}
\label{suppsec:tuning_parameter}
Here, we conduct an in-depth investigation of the real-space charge structure as a function of $t'$ and $V$, shown in Fig.~\ref{supp_fig_real_space}, which provides further support for the combined tuning parameter $V - 4t'$ beyond the collapse of the pair size and binding energy presented in the main text.

We find that the pair's spatial structure is remarkably similar
for the parameter points $(V, \: t')$ equal to $(0, \: -0.2  t)$ or $(1  t, \: 0)$ on the extended-pair side of the crossover;
as well as for the points
$(0, \: 0.2  t)$ or $(-1  t, \: 0)$ on the tightly-bound side of the crossover.
While these points only approximately feature a constant parameter $V-4t'$, they already indicate two important points. 
Namely, going beyond the pair size, the spatially resolved real-space maps confirm that tuning either $V$ or $t'$ leads to very similar pair structures.
Additionally, the comparison emphasizes that the $t'$ term leads to a significantly stronger effect than density interaction $V$ of the same magnitude.
This is particularly apparent for the $(V, \: t') = (1t, \: 0.2t)$ point, which features positive nearest-neighbor connected correlations despite significant repulsive interactions.

Quantum simulation experiments could leverage this effect and exploit the strong binding on the electron-doped side as a robust route towards pairing.
As we demonstrate in Fig.~\ref{supp_fig_real_space}, we expect a diagonal hopping $t' = 0.2  t$ to have a similar effect as significant attractive interactions $V \approx 0.8 \: t$ with a corresponding enhancement of the binding energy confirmed in Fig.~\ref{fig_crossover}(c) of the main text.
This observation is valuable, since diagonal tunneling terms are more readily implementable in contemporary analog quantum simulators than attractive interactions.

In the following section, we investigate the dopant pair on a single elementary plaquette of the square lattice, which presents a microscopic setting in which the combined parameter $V - 4t'$ naturally emerges.

\begin{figure}[t!!]
\centering
\includegraphics[width=\linewidth]{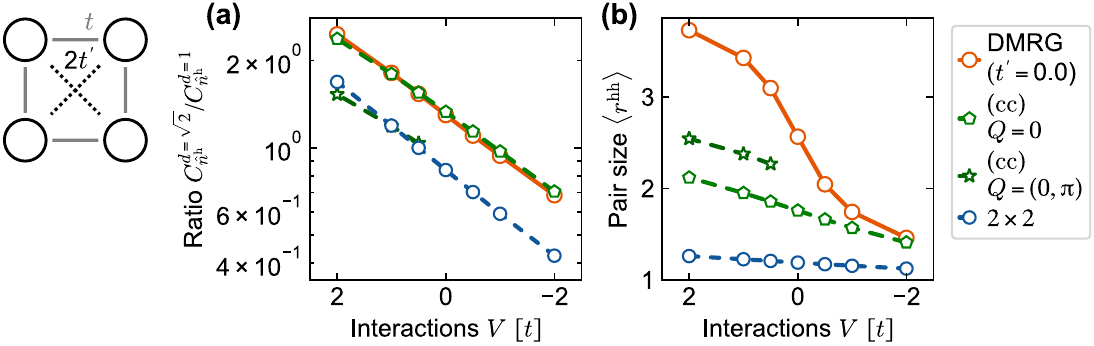}
\caption{
    \textbf{Elementary $\bm{2\times2}$ plaquette.}~
    The fundamental component of the tightly-bound pair configuration has long been argued to be a single $2\times2$ plaquette of the underlying square lattice (sketched on the left), occupied by two dopants accompanied by a spin singlet.
    The tuning parameter $V - 4t'$ naturally emerges in the ground state of this configuration (blue), which correctly predicts the near-exponential scaling of the ratio of nearest-neighbor to next-nearest-neighbor charge correlations as a function of $V$ (\textbf{a}).
    Quantitative agreement to the DMRG ground state in the $8\times8$ $t$-$J$-$V$ model (orange) is achieved in the more sophisticated truncated-basis model of the $(\mathrm{cc})$ channel (green) in the $\bm{Q} = 0$ sector.
    As discussed in Fig.~\ref{fig_crossover} of the main text, the $(\mathrm{cc})$ model also captures the pair size $\langle r^\mathrm{hh} \rangle$ on the tightly-bound side of the crossover, whereas the $2\times2$ plaquette is naturally limited to $\langle r^\mathrm{hh} \rangle \leq \sqrt{2}$ (\textbf{b}).
    On the extended-pair side of the crossover, significantly larger pairs than predicted by the ($\mathrm{cc}$) model are found in the DMRG ground states.
}
\label{supp_fig_2x2_plaquette}
\end{figure}
\section{Elementary $\bm{2 \times 2}$ Plaquette}
\label{suppsec:2x2}
We identify the most basic building block of the tightly-bound pair as the $2 \times 2$ plaquette occupied by two dopants and a spin singlet, in accordance with Ref.~\cite{White1997-HolePairStructures}.
The ground state of this model can be written as
\begin{equation}
    | \Psi \rangle = a \: | \mathrm{NN}  \rangle + b \: | \mathrm{NNN} \rangle \ ,
\end{equation}
where the dopants sit on either nearest-neighboring or diagonal next-nearest-neighboring sites.
Compared to the extended square lattice, the $2 \times 2$ plaquette undercounts the number of diagonal bonds, so we set $t'_{2\times2} = 2  t'$ for the comparison.
In the ground state, the ratio is given by
\begin{align}
    b / a &= -x + \sqrt{x^2 + 2} \\
    \mathrm{with} \quad x &= \frac{J - V + 4  t'}{4  t} \ ,
\end{align}
so the effective tuning parameter $V - 4  t'$ we observe in Sec.~\ref{suppsec:tuning_parameter} naturally emerges here.
As we demonstrate in Fig.~\ref{supp_fig_2x2_plaquette}(a), we find good qualitative agreement between the ratio $b/a$ expected from the $2 \times 2$ plaquette ground state with the ratio
\begin{align}
    (b / a)^2_\mathrm{DMRG} = \frac{\langle \hat{n}^\mathrm{h} \hat{n}^\mathrm{h} \rangle_\mathrm{NNN}}{\langle \hat{n}^\mathrm{h} \hat{n}^\mathrm{h} \rangle_\mathrm{NN}}
\end{align}
obtained from DMRG in the $8 \times 8$ $t$-$J$-$V$ system.
In particular, for the range of interactions $V$ we consider, the DMRG results follow the near-exponential scaling of $C^{d=\sqrt{2}}_{\hat{n}^\mathrm{h}} / C^{d=1}_{\hat{n}^\mathrm{h}}$, predicted from $(b/a)^2 = \left(-x + \sqrt{x^2+2}\right)^2 \approx 2 \mathrm{e}^{-\sqrt2x}$ for small $x$.

While a global offset persists between the expected ratio of correlations from the minimal $2\times2$ plaquette and the larger ground states, this discrepancy is remedied by the more sophisticated truncated-basis prediction in the $\bm{Q}=0$ sector.
We find good quantitative agreement throughout the crossover, emphasizing the importance of geometric-string physics for short-distance dopant configurations.
In contrast, the expected distance between the dopants, first considered in Fig.~\ref{fig_crossover} of the main text and complemented by the expectation from the $2\times2$ plaquette in Fig.~\ref{supp_fig_2x2_plaquette}(b), naturally reveals substantial discrepancies of the pair size on the extended-pair side of the crossover.
\section{Effective Models}
\subsection{Truncated-Basis Model}
\label{suppsec:trunc-bas}
We use the truncated-basis model as an effective description of the tightly bound chargon-chargon pair following our previous works~\cite{Bermes2024-MagneticPolaronsLinear, Homeier2024-ScatteringTheoryMesonsa}.
Here, we briefly discuss the main principles of this method based on the construction of a truncated Krylov space.
In order to construct this basis, we start from a classical N\'eel state and dope two holes on neighboring sites.
We then apply the nearest-neighbor hopping terms of the Hamiltonian up to $\ell_\textrm{max}=10$ times,
\begin{equation}
    \left\{
    \left(
    \prod_{r=1}^n \hat{H}_t \vert_{\langle \bm{j}_r, \bm{k}_r \rangle}
    \right)
    \hat{c}_{\bm{i},\sigma}\hat{c}_{\bm{i}+\bm{\delta},\overline{\sigma}} |\textrm{N\'eel}\rangle
    \right\}_{n\leq \ell_\textrm{max}}\,,
\end{equation}
with $\bm{\delta}\in\{\bm{e}_x,\bm{e}_y\}$ and $\langle \bm{j}_r, \bm{k}_r \rangle$ denoting a sequence of connected nearest-neighbor bonds.
Within this truncated Krylov space, we then first block-diagonalize the full $t$-$t'$-$J$-$V$ Hamiltonian~\eqref{eq:t-J} in center-of-mass momentum eigenbasis and use a Lanczos-type algorithm to numerically determine the ground state.
The main idea of this approach is that the movement of the holes leaves behind a `\textit{string}' of displaced spins.

The hole-hole correlation function $C_{\hat{n}^h}$ shown in Fig.~\ref{fig_real_space_scan_size} of the main text is obtained by computing the expectation value of the connected hole-hole correlator \eqref{eq:connected_correlator} with respect to the ground state obtained within this truncated Hilbert space. Note that this method works in the thermodynamic limit so that the connected and unconnected correlators become identical for a finite number of holes $N_h=2$.

\begin{figure}[t!!]
\centering
\includegraphics[width=\linewidth]{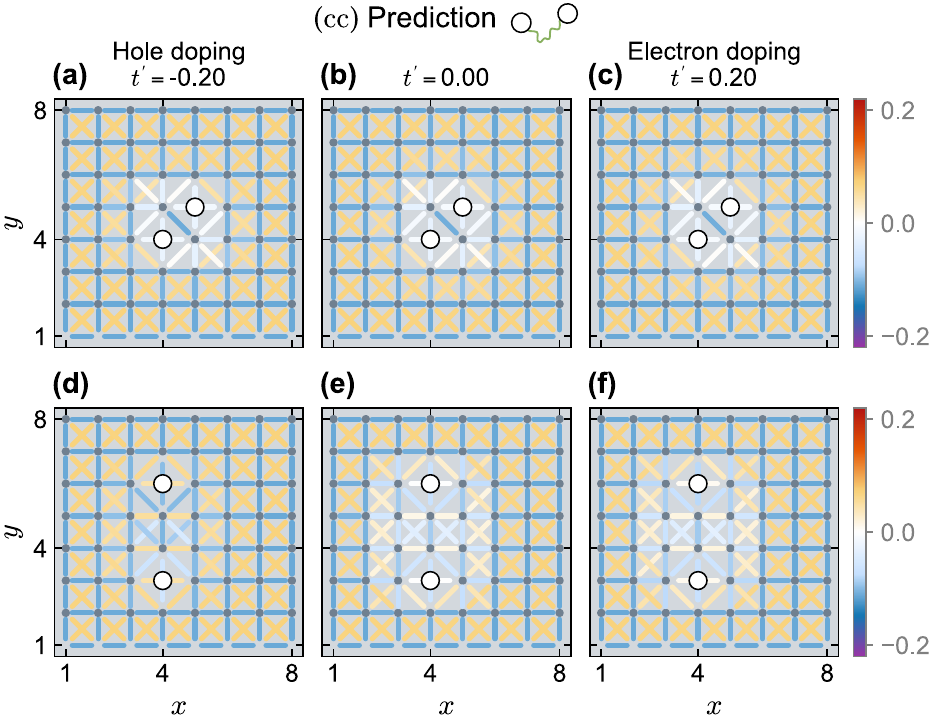}
\caption{
    \textbf{$\bm{(\mathrm{cc})}$ prediction for the four-point correlation function.}~
    Correlations $C_{\hat{S}^z}(\bm{m},\bm{n}|\bm{i}, \bm{j})$ obtained in the $\mathrm{(cc)}$ channel featuring dopants connected by a confining string of displaced spins.
    Cuts of the $t'=0$ cases (b, e) serve as the $(\mathrm{cc})$ reference in Fig.~\ref{fig_extended_pair}(c,f) of the main text.
    (\textbf{a-c}) For dopants in the diagonal NNN configuration, the dopants are accompanied by a strong AFM bond on the central $2 \times 2$ plaquette.
    The $t'$-dependence is very weak.
    This behavior is consistent with a short confining string formed by a single displaced spin.
    (\textbf{d-f}) For dopants in the distance-$3$ configuration, we find weakened spin correlations in the region between the holes in the $t'\geq0$ cases (e, f).
    The area of weakened correlations extends over several $x$, indicating a fluctuating confining string that realizes different paths between the dopants.
    For the $t'=-0.2 t$ case (d), where the $(\mathrm{cc})$ ground state switches to the $\bm{Q}=(0, \: \pi)$ sector, the (N)NN spin correlations are stronger and the signs of the correlations are consistent with only the two spins between the dopants having been displaced compared to the AFM background.
    This behavior indicates a less fluctuating confining string in a straight line between the dopants.
    As discussed in Sec.~\ref{suppsec:trunc-bas}, the broken reflection symmetry in (d) can be attributed to non-unique assignment of string states to spin patterns.
}
\label{supp_fig_hhss_trunc_basis}
\end{figure}

For a quantitative description of the spin-charge correlations, shown in Figs.~\ref{fig_extended_pair} and~\ref{supp_fig_hhss_trunc_basis}, we replace the classical Néel background by the ground state of the AFM Heisenberg model.
We apply the \emph{frozen spin approximation} (FSA)~\cite{Grusdt2019-MicroscopicSpinonchargonTheory}, assuming that the quantum states of the spins remain frozen, i.e., that the motion of the holes displaces a spin without changing its correlations with the surrounding spins.
More precisely, we use the spin correlators in an AFM Heisenberg model from Ref.~\cite{Richter2010} and displace the frozen spins according to the trajectories (or strings) found by the truncated-basis method using a N\'eel background as described above.

Note that there are, in general, multiple distinct strings that will lead to the same physical configuration.
In the truncated basis approach, each physical configuration is only counted once and associated with one of its possible strings.
This is the reason why the four-point dopant-spin correlation functions in Fig.~\ref{supp_fig_hhss_trunc_basis} are not perfectly symmetric under reflection through the perpendicular bisector between the two holes, since the non-unique choice of the strings breaks that symmetry.
\subsection{2-Channel Model}
\label{suppsec:2-channel}
\begin{figure}[t]
    \centering
    \begin{tikzpicture}
      \coordinate (a) at (0,0);
      \coordinate (b) at (3,0);
    
      \draw[dashed] (a) -- (b);
      \node[draw, circle, minimum size=1.2cm, align=center, fill=gray!20] at ($(a)!0.5!(b)$) {$\Pi(\bm{Q})$};
      \node at (3.5,0) {$=$};
      \draw[dashed] (4,0) -- (5,0);
      \node[circle, scale=0.3, align=center,fill=black] at (5,0) {};
      \draw[mid arrow] (5,0) arc (180:0:0.5);
      \node at (5.5, 0.75) {$\bm{k}$};
      \node at (5.5, -0.75) {$\bm{Q}-\bm{k}$};
    
      \draw[mid arrow] (5,0) arc (-180:0:0.5);
      \node[circle, scale=0.3, align=center,fill=black] at (6,0) {};
      \draw[dashed] (6,0) -- (7,0);
      
    \end{tikzpicture}
    \begin{tikzpicture}
      \coordinate (UL) at (1,0);
      \coordinate (UR) at (1,1);
      \coordinate (LL) at (0,0);
      \coordinate (LR) at (0,1);
    
      \draw[fill=gray!20] (LL) rectangle (UR);
      \node at (0.5, 0.5) {$\Gamma$};
      \draw[mid arrow] (-0.5,0)--(0,0);
      \draw[mid arrow] (-0.5,1)--(0,1);
      \draw[mid arrow] (1,0)--(1.5,0);
      \draw[mid arrow] (1,1)--(1.5,1);
      
      \node at (2,0.5) {$=$};

      \draw[mid arrow] (2.5,1) -- (3,0.5);
      \draw[mid arrow] (2.5,0) -- (3,0.5);
      \node[circle, scale=0.3, align=center,fill=black] at (3,0.5) {};
      \draw[dashed] (3,0.5) -- (4,0.5);
      \node[circle, scale=0.3, align=center,fill=black] at (4,0.5) {};
      \draw[mid arrow] (4,0.5) -- (4.5,1);
      \draw[mid arrow] (4,0.5) -- (4.5,0);

      \node at (2,-1) {$+$};

      \draw[mid arrow] (2.5,-1.5) -- (3,-1);
      \draw[mid arrow] (2.5,-0.5) -- (3,-1);
      \node[circle, scale=0.3, align=center,fill=black] at (3,-1) {};
      \draw[dashed] (3,-1) -- (3.5,-1);
      \node[circle, scale=0.3, align=center,fill=black] at (3.5,-1) {};
      \draw[mid arrow] (3.5,-1) arc (-180:0:0.5);
      \draw[mid arrow] (3.5,-1) arc (180:0:0.5);
      \node[circle, scale=0.3, align=center,fill=black] at (4.5,-1) {};
      \draw[dashed] (4.5,-1) -- (5,-1);
      \node[circle, scale=0.3, align=center,fill=black] at (5,-1) {};
      \draw[mid arrow] (5,-1) -- (5.5,-1.5);
      \draw[mid arrow] (5,-1) -- (5.5,-0.5);
      
      \node at (6,-1) {$+\;\cdots$};
    \end{tikzpicture}
    \caption{
    \textbf{The $\bm{(\mathrm{cc})}$ self-energy $\bm{\Pi}$ and the two-particle vertex $\bm{\Gamma}$.}~
    The full lines represent the $(\mathrm{sc})$ propagator.
    The dashed lines represent the $(\mathrm{cc})$ propagator.
    }
    \label{suppfig:self-energy}
\end{figure}
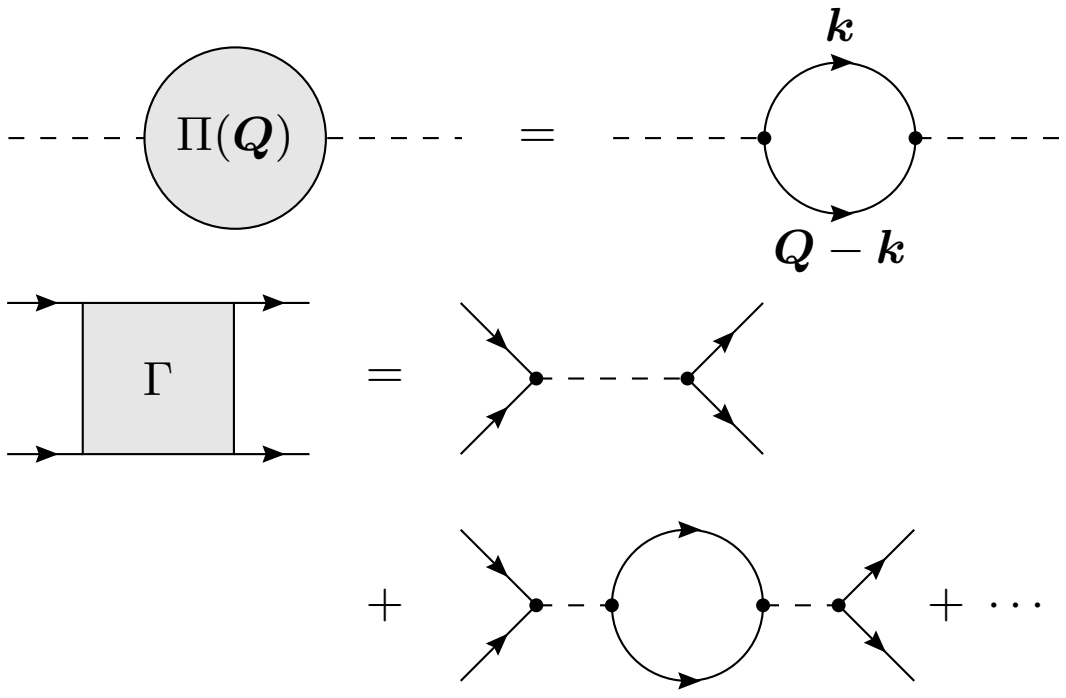
\begin{figure}[t!!]
\centering
\includegraphics[width=\linewidth]{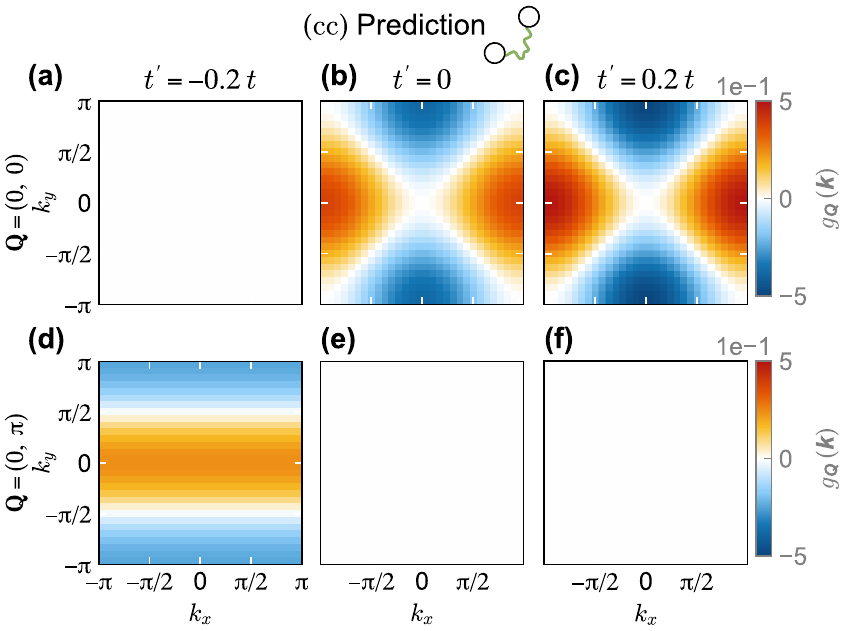}
\caption{
    \textbf{$\bm{(\mathrm{cc})}$ Prediction for momentum-space pairing.}~
    Truncated-basis calculations in the $(\mathrm{cc})$ closed channel, serving as a reference to the DMRG results presented in Fig.~\ref{fig_k_space} of the main text.
    In the truncated-basis case, the c.o.m. momentum $\bm{Q}$ is a good quantum number, meaning that $g_{\bm{Q}}(\bm{k})$ is finite only in the ground-state $\bm{Q}$ sector.
    (\textbf{a-c}) Zero c.o.m. momentum $\bm{Q}=(0,0)$ pairing is predicted as the ground state in the $t'=0$ and $t'=0.2t$ cases.
    The single-channel model predicts a $d_{x^2-y^2}$ pairing structure in agreement with DMRG results.
    (\textbf{d-f}) At a negative $t'=-0.2t$, the $(\mathrm{cc})$ ground state shifts to the $\bm{Q} = (0, \pi)$ sector, aligning with the build-up of weight in the DMRG ground state at decreasing $t'$ (see Fig.~\ref{fig_k_space}).
}
\label{supp_fig_k_space_trunc_basis}
\end{figure}
In order to go beyond the simple 1-channel model describing the tightly bound pair, we employ the effective 2-channel model first proposed in Refs.~\cite{Homeier2025-FeshbachHypothesisHighTc, Homeier2024-ScatteringTheoryMesonsa} and extended in Ref.~\cite{Bermes2026-TwochannelPhysicsLightly}. In this model, we still describe the tightly bound, bi-polaronic, chargon-chargon $(\mathrm{cc})$ pair with the truncated-basis Model of Sec.~\ref{suppsec:trunc-bas}, but now we include the coupling to unbound magnetic polarons.
In the language of scattering theory, the bosonic chargon-chargon excitation forms the closed channel while the magnetic polarons form a scattering continuum or the open channel.

The magnetic polarons are described in a similar truncated-basis framework as the chargon-chargon pair following~\cite{Bermes2024-MagneticPolaronsLinear} and called spinon-chargon $(\mathrm{sc})$.
Like the $(\mathrm{cc})$, the $(\mathrm{sc})$ can be described by a string of displaced spins connecting the chargon to a spin defect, i.e. the spinon.
This means that we again build a truncated Krylov space starting from a doped N\'eel state
\begin{equation}
    \left\{
    \left(
    \prod_{r=1}^n \hat{H}_t \vert_{\langle \bm{j}_r, \bm{k}_r \rangle}
    \right)
    \hat{c}_{\bm{i},\sigma} |\textrm{N\'eel}\rangle
    \right\}_{n\leq \ell_\textrm{max}}\,,
\end{equation}
and then numerically diagonalize the $t$-$t'$-$J$-$V$ Hamiltonian~\eqref{eq:t-J} in this space.

The procedure for computing the coupling-matrix elements connecting the ($\mathrm{cc}$) and two-($\mathrm{sc}$) sector was developed in Ref.~\cite{Homeier2024-ScatteringTheoryMesonsa}.
The main idea is that since we describe the chargon-chargon state as two holes bound by a geometric string of displaced spins, the spin flip-flop $\propto J$ and the diagonal tunneling $\propto t'$ processes can break up this string and thus transform a chargon-chargon into two magnetic polarons and vice versa.
We can then calculate the corresponding matrix elements $V_{\bm{k},\bm{p}}^{nn'}$, to obtain the effective 2-channel Hamiltonian introduced in Ref.~\cite{Bermes2026-TwochannelPhysicsLightly}
\begin{align}
    \hat{\mathcal{H}}_0^{(\textrm{sc})} &= \sum_{\bm{k}, \sigma, n} \epsilon^{(\textrm{sc})}_{\bm{k},n}\hat{f}_{\bm{k},\sigma,n}^{\dagger}\hat{f}_{\bm{k},\sigma,n}\\
    \hat{\mathcal{H}}_0^{(\textrm{cc})} &= \sum_{\bm{k}} \epsilon^{(\textrm{cc})}_{\bm{k}}\hat{b}_{\bm{k}}^{\dagger}\hat{b}_{\bm{k}}\\
    \hat{\mathcal{H}}_{\textrm{int}} &= \sum_{\substack{\bm{k}, \bm{p}\\nn'}} \left( V_{\bm{k},\bm{p}}^{nn'} \hat{f}_{\bm{k},\uparrow,n}^{\dagger}\hat{f}_{\bm{p},\downarrow,n'}^{\dagger}\hat{b}_{\bm{k}+\bm{p}} + \textrm{H.c.}\right) \,,
\end{align}
where $\hat{f}_{\bm{k},\sigma,n}^{\dagger}$ and $\hat{b}_{\bm{k}}^{\dagger}$ create a $(\mathrm{sc})$ and $(\mathrm{cc})$ respectively, with momentum $\bm{k}$ and spin $\sigma = \,\uparrow, \downarrow$.
We include the first $n=1...6$ internal ro-vibrational excitations of the $(\mathrm{sc})$ but focus on the lowest $(\mathrm{cc})$ band. Here, $\epsilon^{(\mathrm{sc})}_{\bm{k},n}$ and $\epsilon^{(\mathrm{cc})}_{\bm{k}}$ are the free dispersion relations of $(\mathrm{sc})$ and $(\mathrm{cc})$ quasi-particles as obtained from the truncated-basis methods.

Note that it was argued in Refs.~\cite{Bermes2024-MagneticPolaronsLinear, Bermes2026-TwochannelPhysicsLightly}, that the truncated-basis Method includes a constant energy shift that is hard to converge.
This implies that we do not know the bare energy offset $\Delta E=\mathrm{min}(\epsilon^\mathrm{(cc)}_{\bm{k}})-2\mathrm{min}(\epsilon^\mathrm{(sc)}_{\bm{k}})$ between the $(\mathrm{cc})$ and $(\mathrm{sc})$ channels with sufficient accuracy from the truncated-basis model alone.
In Ref.~\cite{Bermes2026-TwochannelPhysicsLightly}, this free parameter of the two-channel model was fitted by comparing the pair spectra to an MPS time-evolution calculation.
Even though this was done for the $t$-$J$ model on a $4$-leg cylinder with $t/J=3$, we use the same value of $\Delta E=0.0767t$ for $t'=V=0$ to calibrate the constant energy shift. Thus, the two-channel model we employ in this work has no free fitting parameter but still agrees remarkably well with the DMRG results, as shown in the main text.

To compute the binding energies reported in Fig.~\ref{fig_crossover}, we employ the Thouless criterion~\cite{Thouless1960} and identify the binding energy of the holes as the energy of the lowest pole of the 2-particle vertex function $\Gamma(\bm{k}_1,\bm{k}_2,\bm{q}; \omega_1,\omega_2,\nu)$ for the lowest $(\mathrm{sc})$ band $n=1$, where $\bm{q}$ defines the exchanged momentum.
In our case, where there are only 2 holes present in the system, this vertex can be expressed as
\begin{widetext}
\begin{equation}
    \Gamma(\bm{k}_1,\bm{k}_2,\bm{q}; \omega_1,\omega_2,\nu) = \dfrac{V^{*}_{\bm{k}_1,\bm{k}_2}V_{\bm{k}_1+\bm{q},\bm{k}_2-\bm{q}}}{\omega_1 + \omega_2 - \epsilon^\textrm{(cc)}_{\bm{k}_1+\bm{k}_2} - \Pi(\bm{k}_1+\bm{k}_2, \omega_1 + \omega_2)}\,,
    \label{eq:vertex-function}
\end{equation}
\end{widetext}
where $\Pi(\bm{Q},\nu)$ is the chargon-chargon self energy as shown in Fig.~\ref{suppfig:self-energy},
\begin{equation}
    \label{eq:cc-self-energy-zero-doping}
    \Pi(\bm{Q}, \nu) = \sum_{nn'}\int \dfrac{d^2\bm{p}}{(2\pi)^2} \dfrac{|V_{\bm{p}, \bm{Q}-\bm{p}}^{nn'}|^2}{\nu - \epsilon^{\textrm{sc}}_{\bm{p},n} - \epsilon^{\textrm{sc}}_{\bm{Q}-\bm{p},n'} + i\eta}\,.
\end{equation}
We then extract the binding energy of the hole pairs by finding the roots of the real part of the denominator in Eq.~\eqref{eq:vertex-function}.
\section{Observables in the $\bm{(\mathrm{cc})}$ Channel}
\label{suppsec:hhss_from_cc}
Here, we discuss the expectations from the geometric-string prediction in more detail and compare different values of $t'$ in Figs.~\ref{supp_fig_k_space_trunc_basis} and~\ref{supp_fig_hhss_trunc_basis}.
In momentum space, Fig.~\ref{supp_fig_k_space_trunc_basis} displays the $(\mathrm{cc})$ prediction for the pairing amplitude $g_{\bm{Q}}(\bm{k})$.
The truncated-basis calculation predicts $d$-wave pairing in the $(\mathrm{cc})$ ground state at $\bm{Q}=(0,0)$ for $t'\geq 0$ (see Fig.~\ref{supp_fig_k_space_trunc_basis}(b,c)).
For a negative value $t'=-0.2t$, the $(\mathrm{cc})$ ground-state c.o.m. momentum switches to the $\bm{Q} = (0, \pi)$ sector (see Fig.~\ref{supp_fig_k_space_trunc_basis}(d)).
This change of ground-state pair momentum illustrates the closely matched energy between the two sectors at $t'\leq0$.
A coupling between the open channel and both of these closed-channel sectors is thus expected to naturally lead to the superposition of pair momenta in a finite system, as observed in the DMRG ground state (cf. Fig.~\ref{fig_k_space} of the main text).
Our truncated-basis approach to the $(\mathrm{cc})$ channel alone does not show such a superposition, since here $\bm{Q}$ is a good quantum number.

In addition to the momentum-space pair structure, we discuss the spin-charge correlations expected in the $(\mathrm{cc})$ ground state in the following.
As we show in Fig.~\ref{fig_extended_pair} of the main text, we find very good agreement between this $\mathrm{(cc)}$ prediction and the DMRG results on the electron-doped (i.e., tightly-bound) side.

For dopants in the next-nearest-neighbor configuration, we expect the most important confining-string configuration to be a single displaced spin with respect to the AFM background.
This picture is confirmed by the four-point correlations in the ($\mathrm{cc}$) channel, displayed in Figs.~\ref{supp_fig_hhss_trunc_basis}(a-c).
The correlations show that the dopants share a $2\times 2$ plaquette with a strongly antiferromagnetic diagonal bond of almost the same strength as nearest-neighbor bonds in the AFM background.
As expected from this simple picture of the short confining string, the correlations between the $2\times 2$ plaquette and the surrounding AFM, and the $t'$-dependence of the correlations are both very weak.
These predictions from the ($\mathrm{cc}$) channel are in good agreement with our DMRG results on the tightly-bound side of the crossover.
In contrast, the ($\mathrm{cc}$) predictions deviate qualitatively from the DMRG results on the extended-pair side of the crossover.

The four-point correlations tell a similar story for holes in the distance-$3$ configuration.
For $t'\geq0$, where the $\mathrm{(cc)}$ ground state is in the $\bm{Q} = (0, \: 0)$ sector, we find a wide region of weakened spin correlations between the dopants (Fig.~\ref{supp_fig_hhss_trunc_basis}(e,f)), 
suggesting different fluctuating paths of the confining string.
Again, this behavior is in good agreement with the DMRG results on the electron-doped side.

In the $t' = -0.2  t$ case, where the $\mathrm{(cc)}$ ground state is at $\bm{Q} = (0, \: \pi)$, the correlations remain stronger.
The pattern observed in the signs of the spin correlations suggests that only the two spins directly in between the dopants have been displaced, consistent with an only minimally fluctuating confining string.

However, neither this straight-line string nor the fluctuating strings in the $\bm{Q} = (0, \: 0)$ sector match the DMRG observations on the hole-doped side.
In particular, the confining-string picture always results in significant diagonal NNN (anti-)correlations between the spins neighboring the dopants.
In contrast, the DMRG results show significantly weaker `polaron-like' correlations.
\begin{figure*}[t!!]
\centering
\includegraphics[width=\textwidth]{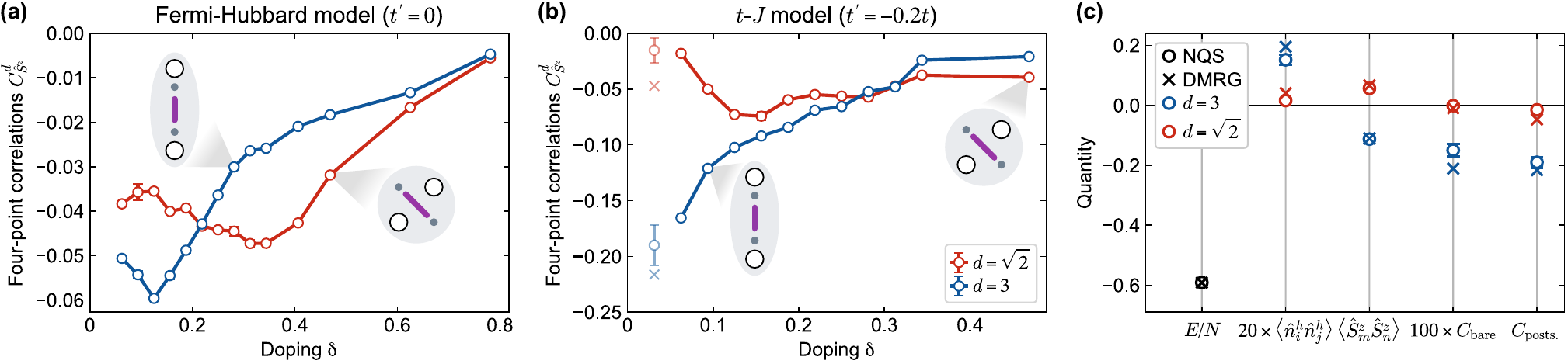}
\caption{
    \textbf{Pairing crossover as a function of doping.}~
    NQS calculations in the Fermi-Hubbard and $t$-$J$ models on $8\times8$ systems with periodic boundary conditions (PBCs).
    Starting from the low-doping limit, discussed in detail in the main text, a change in the character of the pairs is identified by the spin texture surrounding the dopants.
    (\textbf{a}) In the Fermi-Hubbard model at $t'=0$, the four-point correlations $C_{\hat{S}^z}(\bm{m}, \bm{n} | \bm{i}, \bm{j})$ indicate anti-aligned spins occupying the sites in between dopants in the distance-$3$ configuration (blue) and on the diagonal separating dopants in the next-nearest-neighbor configuration (red).
    As the doping is increased to a substantial intermediate value $\delta \approx 0.35$, the next-nearest-neighbor spin correlations increase significantly, despite the overall weakening of AFM correlations.
    Relative to the weakening correlations in the $d=3$ configuration, the combined charge-spin signature indicates a shift towards more tightly-bound pairing, i.e. toward the BEC side of the crossover, as a function of doping.
    The data are the same as in Fig.~\ref{fig_extended_pair}(g) of the main text.
    (\textbf{b}) In the $t$-$J$ model on the hole-doped side ($t'=-0.2t$), the same trends as in the Fermi-Hubbard model are observed.
    Due to the non-zero value of $t'$, the doping scan starts on the extended-pair side of the single-pair crossover, identified by substantial AFM correlations only in the distance-$3$ configuration.
    The shaded symbols show the two-dopant reference in the OBC system, comparing the NQS (circles) and DMRG (crosses) simulations.
    The solid line corresponds to the doping scan in the PBC system.
    With increasing doping, the next-nearest-neighbor correlations again increase, indicating a shift of the pairs' character toward the BEC regime.
    The diagonal correlations reach their maximum close to the expected optimum doping $\delta \approx 1/8$ and the comparable magnitude to the $d=3$ correlations indicate a system close to resonance.
    (\textbf{c}) Handshake of the DMRG and NQS methods in the single-pair limit of the $8\times8$ $t$-$J$ model with OBCs.
    In this setting, used throughout most of the main text, the two methods closely agree on the energy per particle $E/N$.
    The two- and four-point correlation functions also show good overall agreement with the remaining deviations on the order of the NQS errorbars.
    Errorbars denote error of the mean determined from $10\:000$ samples.
    In this OBC case, the correlations are determined for fixed positions of the dopants $(\bm{i}, \bm{j})$ in the center of the lattice; the same positions as in Fig.~\ref{fig_extended_pair}(a,d) of the main text.
    In the PBC cases of (a,b) the four-point correlations are averaged over all sites of the lattice.
    The bare charge correlations $\langle n_{\bm{i}} n_{\bm{j}} \rangle$ and $C_\mathrm{bare}(\bm{m}, \bm{n}| \bm{i}, \bm{j}) = \langle \hat{n}^\mathrm{h}_{\bm{i}} \hat{n}^\mathrm{h}_{\bm{j}} \hat{S}^z_{\bm{m}} \hat{S}^z_{\bm{n}} \rangle$ are multiplied by arbitrary scaling factors to facilitate visual comparison.
    The four-point correlators in the rightmost column, $C_\mathrm{posts.}$, are the same as in (b).
    The NQS thrive at intermediate doping, where the DMRG simulations become very challenging due to the increased entanglement in the finite-doping system.
}
\label{supp_fig_finite_doping}
\end{figure*}
\section{Neural Quantum States}
\label{suppsec:NQS}
To study the doping-dependence of the four-point correlator $C_{\hat{S}^z}(\bm{m}, \bm{n} | \bm{i}, \bm{j})$, we use neural quantum states (NQS), specifically Gutzwiller-projected hidden fermion determinant states (G-HFDS)~\cite{langeboehler2025simulating,Moreno2022}.
This ansatz has been established for the $t$-$J$ model at finite doping in Ref.~\cite{langeboehler2025simulating}, demonstrating high accuracy and efficiency, especially in the intermediate doping regime.
Related NQS architectures based on determinants and Pfaffians have been employed e.g. for studying the single-layer Fermi-Hubbard model~\cite{Roth2025-SuperconductivityTwodimensionalHubbard, Gu2025-SolvingHubbardModel, Liu2025-AccurateSimulationHubbard, Moreno2022, sharma2025comparingsymmetrizeddeterminantneural, chen2025neuralnetworkaugmentedpfaffianwavefunctions, Rende2026-Superconductivity$t$$t$Hubbarda,chen2026extremecompetitionstripessuperconductivity}, multi-layer $t$-$J$ systems~\cite{lange2026mixDPfaffian} and multi-band Fermi-Hubbard models~\cite{lange2026Threeband}.

The underlying idea of HFDS is motivated from free fermions, where for a Fock basis configuration
$\vert \mathbf{\sigma}\rangle
=
\hat{c}_{I_1}^\dagger\cdots\hat{c}_{I_N}^\dagger\vert 0\rangle$,
the corresponding wave-function amplitude is given by a Slater determinant,
\begin{align}
\langle \psi_0\vert \sigma\rangle = \psi_0(\mathbf{\sigma})
=
\det(\mathbf{\sigma}\star\mathbf{u}_v).
\end{align}
Here, $\mathbf{\sigma}\star\mathbf{u}_v$ selects the rows of $\mathbf{u}_v$ corresponding to the occupied single-particle states~\cite{Becca_Sorella_2017}.
For interacting fermions, one can enlarge the physical Hilbert space by $M_h$ ancilla \textit{hidden} fermions with orbitals $\mathbf{u}_v$. These hidden fermions can be integrated out by making  $\mathbf{u}_v$ a function of the visible fermion occupancies, resulting in the ansatz
\begin{align}
\psi_{\rm HFDS}(\mathbf{\sigma})
=
\det
\begin{pmatrix}
\mathbf{\sigma}\star\mathbf{u}_v
&
\mathbf{\sigma}\star\mathbf{u}_{vh,1}
\\
\mathbf{u}_{vh,2}(\mathbf{\sigma})
&
\mathbf{u}_h(\mathbf{\sigma})
\end{pmatrix},
\label{eq:HFDS}
\end{align}
where the configuration-dependent matrix $\mathbf{u}_h(\mathbf{\sigma})$ is parametrized by a neural network~\cite{chen2025neuralnetworkaugmentedpfaffianwavefunctions}.
Here, we use a convolutional neural network with $n_l=4$ layers, $f=30$ features and kernel size $K=4$. We use $M_h=10$.
The G-HFDS is obtained by projecting out doubly occupied sites using the Gutzwiller projector $\hat{\mathcal{P}}_\mathrm{G}$, resulting in
\begin{align}
    \psi_{\rm G-HFDS}(\mathbf{\sigma})=\hat{\mathcal{P}}_\mathrm{G}\, \psi_{\rm HFDS}(\mathbf{\sigma})\, .
\end{align}
In Fig.~\ref{supp_fig_finite_doping}(c), the NQS correlations and energies are compared to the DMRG results.
We note that the NQS estimation of the four-point correlator is particularly challenging for the two-hole ground-state, where we have found that different random seeds and mean-field initializations can yield different results.
Importantly, this is precisely the regime in which accurate DMRG simulations are possible, facilitating a handshake approach that involves both methods.
\section{Finite Doping}
\label{suppsec:finite_doping}
Moving beyond the single-pair limit, we perform NQS calculations in both the Fermi-Hubbard and $t$-$J$ models at finite doping.
In Fig.~\ref{supp_fig_finite_doping}(a,b), we provide evidence that increasing the doping $\delta$ moves the system towards the tightly-bound pair side of the crossover in both models.

As we discuss in Fig.~\ref{fig_extended_pair} of the main text, the four-point correlations $C_{\hat{S}^z}(\bm{m}, \bm{n}|\bm{i}, \bm{j})$ become a highly valuable tool for characterizing the pairing at elevated $\delta$ and in the Fermi-Hubbard Hilbert space.
In both of these cases, the density correlations $C_{\hat{n}^h}^{\mathrm{(c)}}$ no longer provide a clear picture of the real-space pair structure.
Instead, we associate the two types of pairs with the characteristic spin textures surrounding them.
Specifically, we associate the extended pair with strong spin-singlet correlations of the two spins separating dopants in the distance-$3$ configuration and the tightly-bound pair with the development of a spin singlet on the elementary plaquette shared with dopants in the diagonal next-nearest-neighbor configuration.

In Fig.~\ref{supp_fig_finite_doping}(a,b), we track these signatures as a function of doping $\delta$ using NQS in $8\times8$ Fermi-Hubbard and $t$-$J$ lattices.
The NQS representation does not face the exponentially increasing computational complexity with the width of the system $L_y$ that limits MPS, and, additionally, allows us to work with fully periodic boundary conditions (PBCs).
Details about the method and our implementation are provided in Sec.~\ref{suppsec:NQS}.

For the comparison, we work with different values of $t'$ in the Fermi-Hubbard and $t$-$J$ models, to cover two important cases.
In the Fermi-Hubbard system, we consider the evolution with doping in the vanilla model at $t'=0$, shown in Fig.~\ref{supp_fig_finite_doping}(a).
In the low-doping limit, we find negative four-point correlations for both the tightly-bound and extended pair configurations.
As the doping $\delta$ is increased, the negative correlations in the distance-$3$ configuration become weaker.
In contrast, the correlations in the next-nearest-neighbor configuration become stronger up to a large intermediate doping $\delta \approx 0.35$.
This feature is remarkable because the overall spin correlations in the cuprates and their microscopic model representations consistently become weaker with increasing doping.
By associating the four-point correlations with the two distinct types of pairing, the data suggests that the character of the pairs making up the finite-doping ground state becomes significantly more tightly bound with increasing $\delta$.
Thus, in the language of the BCS-BEC crossover, we predict the vanilla model at $t'=0$ to be close to the crossover point at low doping and to show a shift towards the BEC side with increasing $\delta$.

In the $t$-$J$ case, displayed in Fig.~\ref{supp_fig_finite_doping}(b), we instead study the hole-doped model at $t'=-0.2t$.
We observe the same trends as in the Fermi-Hubbard case, meaning that the next-nearest-neighbor correlations initially increase with doping and the system moves from the BCS regime closer to the crossover point with finite doping.
Interestingly, the correlation functions become comparable close to the typical optimum doping value of $\delta \approx 1/8$, supporting the close-to-resonance scenario in hole-doped systems.
Furthermore, as we mention in the main text, the shift in the direction of the BEC side with increasing doping is in agreement with remarkable recent experimental results in cuprates~\cite{Jeong2026-BCSBECCrossoverDriven}.

\newpage
\bibliographystyle{apsrev4-1}
\bibliography{pairing_paper_2, suppmat}
\end{document}